\documentclass[
  aps,
  prd,
  reprint,
  amsmath,amssymb,
  superscriptaddress,
  nofootinbib,
  floatfix
]{revtex4-2}

\usepackage{graphicx}
\usepackage{siunitx}
\usepackage[colorlinks=true,linkcolor=blue,citecolor=blue,urlcolor=blue]{hyperref}

\graphicspath{{figs/}}

\newcommand{\SPB}{EUSO-SPB2}
\newcommand{\CT}{Cherenkov Telescope}
\newcommand{\FT}{Fluorescence Telescope}
\newcommand{\pe}{\mathrm{p.e.}}
\newcommand{\AOm}{A\Omega}
\newcommand{\avgAOm}{\langle A\Omega(E)\rangle}
\newcommand{\lgE}{\log_{10}(E/\mathrm{GeV})}
\newcommand{\Offline}{\mbox{$\overline{\rm Off}$\hspace{.05em}\raisebox{.3ex}{$\underline{\rm line}\enspace$}}}
\newcommand{\dashcolrule}{\noalign{\hbox to\hsize{\xleaders\hbox to 4pt{\hss
  \vrule height\arrayrulewidth depth 0pt width 2pt\hss}\hfill}}}

\begin{document}

\title{Observation of PeV-scale cosmic rays with the \SPB{} \CT{}}

\author{J.H.~Adams~Jr.}
\affiliation{University of Alabama in Huntsville, Huntsville, AL, USA}
\author{D.~Allard}
\affiliation{Universit\'e de Paris, CNRS, AstroParticule et Cosmologie, F-75013 Paris, France}
\author{P.~Alldredge}
\affiliation{University of Alabama in Huntsville, Huntsville, AL, USA}
\author{L.~Anchordoqui}
\affiliation{Lehman College, City University of New York (CUNY), Bronx, NY, USA}
\author{A.~Anzalone}
\affiliation{Istituto Nazionale di Fisica Nucleare - Sezione di Catania, Catania, Italy}
\affiliation{INAF - Istituto di Astrofisica Spaziale e Fisica Cosmica di Palermo, Palermo, Italy}
\author{M.~Bagheri}
\noaffiliation
\author{M.~Battisti}
\affiliation{Istituto Nazionale di Fisica Nucleare - Sezione di Torino, Turin, Italy}
\affiliation{Universit\'e de Paris, CNRS, AstroParticule et Cosmologie, F-75013 Paris, France}
\author{R.~Bellotti}
\affiliation{Istituto Nazionale di Fisica Nucleare - Sezione di Bari, Bari, Italy}
\affiliation{Universit\`a degli Studi di Bari Aldo Moro, Bari, Italy}
\author{A.A.~Belov}
\affiliation{Skobeltsyn Institute of Nuclear Physics, Lomonosov Moscow State University, Moscow,
  Russia}
\affiliation{Faculty of Physics, Lomonosov Moscow State University, Moscow, Russia}
\author{M.~Bertaina}
\affiliation{Istituto Nazionale di Fisica Nucleare - Sezione di Torino, Turin, Italy}
\affiliation{Dipartimento di Fisica, Universit\`a di Torino, Turin, Italy}
\author{P.F.~Bertone}
\affiliation{NASA Marshall Space Flight Center, Huntsville, AL, USA}
\author{S.~Blin-Bondil}
\affiliation{Universit\'e de Paris, CNRS, AstroParticule et Cosmologie, F-75013 Paris, France}
\author{I.~Buckland}
\affiliation{Colorado School of Mines, Golden, CO, USA}
\author{J.~Burton}
\affiliation{University of Alabama in Huntsville, Huntsville, AL, USA}
\author{F.~Cafagna}
\affiliation{Istituto Nazionale di Fisica Nucleare - Sezione di Bari, Bari, Italy}
\affiliation{Universit\`a degli Studi di Bari Aldo Moro, Bari, Italy}
\author{R.~Caruso}
\affiliation{Dipartimento di Fisica e Astronomia ``Ettore Majorana'', Universit\`a di Catania,
  Catania, Italy}
\affiliation{Istituto Nazionale di Fisica Nucleare - Sezione di Catania, Catania, Italy}
\author{M.~Casolino}
\affiliation{Istituto Nazionale di Fisica Nucleare - Sezione di Roma Tor Vergata, Rome, Italy}
\affiliation{Dipartimento di Fisica, Universit\`a di Roma Tor Vergata, Rome, Italy}
\affiliation{RIKEN, Wako, Japan}
\author{K.~\v{C}ern\'{y}}
\affiliation{Joint Laboratory of Optics, Faculty of Science, Palack\'{y} University, Olomouc, Czech
  Republic}
\author{M.J.~Christl}
\affiliation{NASA Marshall Space Flight Center, Huntsville, AL, USA}
\author{R.~Colalillo}
\affiliation{Istituto Nazionale di Fisica Nucleare - Sezione di Napoli, Naples, Italy}
\affiliation{Dipartimento di Fisica ``Ettore Pancini'', Universit\`a di Napoli Federico II, Naples,
  Italy}
\author{H.J.~Crawford}
\affiliation{Space Sciences Laboratory, University of California, Berkeley, CA, USA}
\author{A.~Creusot}
\affiliation{Universit\'e de Paris, CNRS, AstroParticule et Cosmologie, F-75013 Paris, France}
\author{A.~Cummings}
\affiliation{Pennsylvania State University, University Park, PA, USA}
\author{J.~Desiato}
\affiliation{Colorado School of Mines, Golden, CO, USA}
\author{R.~Diesing}
\affiliation{University of Chicago, Chicago, IL, USA}
\author{A.~Di~Nola}
\affiliation{Istituto Nazionale di Fisica Nucleare - Sezione di Napoli, Naples, Italy}
\affiliation{Dipartimento di Fisica ``Ettore Pancini'', Universit\`a di Napoli Federico II, Naples,
  Italy}
\author{T.~Ebisuzaki}
\affiliation{RIKEN, Wako, Japan}
\author{J.~Eser}
\affiliation{Columbia University, New York, NY, USA}
\author{F.~Fenu}
\affiliation{ASI (Agenzia Spaziale Italiana), Rome, Italy}
\author{S.~Ferrarese}
\affiliation{Istituto Nazionale di Fisica Nucleare - Sezione di Torino, Turin, Italy}
\affiliation{Dipartimento di Fisica, Universit\`a di Torino, Turin, Italy}
\author{G.~Filippatos}
\email[Contact author: ]{gfil@uchicago.edu}
\affiliation{University of Chicago, Chicago, IL, USA}
\author{W.W.~Finch}
\affiliation{Colorado School of Mines, Golden, CO, USA}
\author{F.~Flaminio}
\affiliation{Istituto Nazionale di Fisica Nucleare - Sezione di Napoli, Naples, Italy}
\affiliation{Dipartimento di Fisica ``Ettore Pancini'', Universit\`a di Napoli Federico II, Naples,
  Italy}
\author{S.~Flannery}
\affiliation{University of Chicago, Chicago, IL, USA}
\author{C.~Fornaro}
\affiliation{International Telematic University UNINETTUNO, Rome, Italy}
\author{N.~Friedlander}
\affiliation{University of Chicago, Chicago, IL, USA}
\author{D.~Fuehne}
\affiliation{Colorado School of Mines, Golden, CO, USA}
\author{C.~Fuglesang}
\affiliation{KTH Royal Institute of Technology, Stockholm, Sweden}
\author{D.~Garg}
\affiliation{University of Iowa, Iowa City, IA, USA}
\author{E.~Gazda}
\affiliation{University of California, Riverside, CA, USA}
\author{A.~Golzio}
\affiliation{Istituto Nazionale di Fisica Nucleare - Sezione di Torino, Turin, Italy}
\affiliation{Dipartimento di Fisica, Universit\`a di Torino, Turin, Italy}
\author{F.~Guarino}
\affiliation{Istituto Nazionale di Fisica Nucleare - Sezione di Napoli, Naples, Italy}
\affiliation{Dipartimento di Fisica ``Ettore Pancini'', Universit\`a di Napoli Federico II, Naples,
  Italy}
\author{C.~Gu\'epin}
\affiliation{Laboratoire Univers et Particules de Montpellier (LUPM), Universit\'e de Montpellier,
  CNRS/IN2P3, F-34095 Montpellier, France}
\author{T.~Heibges}
\affiliation{Colorado School of Mines, Golden, CO, USA}
\author{E.G.~Judd}
\affiliation{Space Sciences Laboratory, University of California, Berkeley, CA, USA}
\author{P.A.~Klimov}
\affiliation{Skobeltsyn Institute of Nuclear Physics, Lomonosov Moscow State University, Moscow,
  Russia}
\affiliation{Faculty of Physics, Lomonosov Moscow State University, Moscow, Russia}
\author{J.F.~Krizmanic}
\affiliation{NASA Goddard Space Flight Center, Greenbelt, MD, USA}
\author{V.~Kungel}
\affiliation{Colorado School of Mines, Golden, CO, USA}
\author{L.~Kupari}
\affiliation{University of Iowa, Iowa City, IA, USA}
\author{E.~Kuznetsov}
\affiliation{University of Alabama in Huntsville, Huntsville, AL, USA}
\author{M.~Manfrin}
\affiliation{Istituto Nazionale di Fisica Nucleare - Sezione di Torino, Turin, Italy}
\affiliation{Dipartimento di Fisica, Universit\`a di Torino, Turin, Italy}
\author{W.~Marsza{\l}}
\affiliation{National Centre for Nuclear Research, Warsaw, Poland}
\author{J.N.~Matthews}
\affiliation{University of Utah, Salt Lake City, UT, USA}
\author{K.~Mehling}
\affiliation{University of Chicago, Chicago, IL, USA}
\author{M.~Mese}
\affiliation{Istituto Nazionale di Fisica Nucleare - Sezione di Napoli, Naples, Italy}
\author{S.S.~Meyer}
\affiliation{University of Chicago, Chicago, IL, USA}
\author{M.~Mignone}
\affiliation{Istituto Nazionale di Fisica Nucleare - Sezione di Torino, Turin, Italy}
\author{H.~Miyamoto}
\affiliation{Istituto Nazionale di Fisica Nucleare - Sezione di Torino, Turin, Italy}
\affiliation{Dipartimento di Fisica, Universit\`a di Torino, Turin, Italy}
\author{A.S.~Murashov}
\affiliation{Skobeltsyn Institute of Nuclear Physics, Lomonosov Moscow State University, Moscow,
  Russia}
\author{J.~M.~Nachtman}
\affiliation{University of Iowa, Iowa City, IA, USA}
\author{A.V.~Olinto}
\affiliation{Columbia University, New York, NY, USA}
\author{Y.~Onel}
\affiliation{University of Iowa, Iowa City, IA, USA}
\author{G.~Osteria}
\affiliation{Istituto Nazionale di Fisica Nucleare - Sezione di Napoli, Naples, Italy}
\author{B.~Panico}
\affiliation{Istituto Nazionale di Fisica Nucleare - Sezione di Napoli, Naples, Italy}
\author{E.~Parizot}
\affiliation{Universit\'e de Paris, CNRS, AstroParticule et Cosmologie, F-75013 Paris, France}
\affiliation{Institut Universitaire de France (IUF), Paris, France}
\author{T.~Paul}
\affiliation{Columbia University, New York, NY, USA}
\author{M.~Pech}
\affiliation{Joint Laboratory of Optics, Faculty of Science, Palack\'{y} University, Olomouc, Czech
  Republic}
\author{F.~Perfetto}
\affiliation{Istituto Nazionale di Fisica Nucleare - Sezione di Napoli, Naples, Italy}
\affiliation{Dipartimento di Fisica ``Ettore Pancini'', Universit\`a di Napoli Federico II, Naples,
  Italy}
\author{L.W.~Piotrowski}
\affiliation{National Centre for Nuclear Research, Warsaw, Poland}
\author{Z.~Plebaniak}
\affiliation{Istituto Nazionale di Fisica Nucleare - Sezione di Roma Tor Vergata, Rome, Italy}
\affiliation{Dipartimento di Fisica, Universit\`a di Roma Tor Vergata, Rome, Italy}
\author{J.~Posligua}
\affiliation{University of Iowa, Iowa City, IA, USA}
\author{G.~Pr\'ev\^ot}
\affiliation{Universit\'e de Paris, CNRS, AstroParticule et Cosmologie, F-75013 Paris, France}
\author{M.~Przybylak}
\affiliation{University of \L{}\'{o}d\'{z}, \L{}\'{o}d\'{z}, Poland}
\author{P.~Reardon}
\affiliation{University of Alabama in Huntsville, Huntsville, AL, USA}
\author{M.H.~Reno}
\affiliation{University of Iowa, Iowa City, IA, USA}
\author{M.~Ricci}
\affiliation{Istituto Nazionale di Fisica Nucleare - Laboratori Nazionali di Frascati, Frascati,
  Italy}
\author{O.F.~Romero~Matamala}
\noaffiliation
\author{F.~Sarazin}
\affiliation{Colorado School of Mines, Golden, CO, USA}
\author{P.~Schov\'{a}nek}
\affiliation{Institute of Physics of the Czech Academy of Sciences, Prague, Czech Republic}
\author{V.~Scotti}
\affiliation{Istituto Nazionale di Fisica Nucleare - Sezione di Napoli, Naples, Italy}
\affiliation{Dipartimento di Fisica ``Ettore Pancini'', Universit\`a di Napoli Federico II, Naples,
  Italy}
\author{K.~Shinozaki}
\affiliation{National Centre for Nuclear Research, Warsaw, Poland}
\author{J.F.~Soriano}
\affiliation{Lehman College, City University of New York (CUNY), Bronx, NY, USA}
\author{B.K.~Stillwell}
\affiliation{University of Chicago, Chicago, IL, USA}
\author{J.~Szabelski}
\affiliation{Stefan Batory Academy of Applied Sciences, Skierniewice, Poland}
\author{Y.~Takizawa}
\affiliation{RIKEN, Wako, Japan}
\author{C.~Trimarelli}
\affiliation{GSSI (Gran Sasso Science Institute), L’Aquila, Italy}
\affiliation{INFN - Laboratori Nazionali del Gran Sasso, Assergi, L’Aquila, Italy}
\author{D.~Trofimov}
\affiliation{Universit\'e de Paris, CNRS, AstroParticule et Cosmologie, F-75013 Paris, France}
\affiliation{Skobeltsyn Institute of Nuclear Physics, Lomonosov Moscow State University, Moscow,
  Russia}
\author{F.~Unel}
\affiliation{KTH Royal Institute of Technology, Stockholm, Sweden}
\author{V.~Vagelli}
\affiliation{ASI (Agenzia Spaziale Italiana), Rome, Italy}
\author{L.~Valore}
\affiliation{Istituto Nazionale di Fisica Nucleare - Sezione di Napoli, Naples, Italy}
\affiliation{Dipartimento di Fisica ``Ettore Pancini'', Universit\`a di Napoli Federico II, Naples,
  Italy}
\author{T.~M.~Venters}
\affiliation{NASA Goddard Space Flight Center, Greenbelt, MD, USA}
\author{J.~Watts~Jr.}
\affiliation{University of Alabama in Huntsville, Huntsville, AL, USA}
\author{L.~Wiencke}
\affiliation{Colorado School of Mines, Golden, CO, USA}
\author{H.~Wistrand}
\affiliation{Colorado School of Mines, Golden, CO, USA}
\author{R.~Young}
\affiliation{NASA Marshall Space Flight Center, Huntsville, AL, USA}

\collaboration{JEM-EUSO Collaboration}
\noaffiliation

\date{\today}

\begin{abstract}

The science goals of the Extreme Universe Space Observatory on a Super Pressure Balloon 2 (\SPB{})
are to search for upward-moving extensive air showers sourced from tau-neutrino interactions in the
Earth and to demonstrate the detection of cosmic-ray extensive air showers (EAS) from a near-space
environment. \SPB{} was designed to detect the air fluorescence signal from cosmic-ray EAS and the
beamed Cherenkov light from up-going and near-horizontal EAS which never reach the ground. We focus
here on the analysis of the detection of beamed Cherenkov light from cosmic ray initiated EAS using
the first silicon-photomultiplier (SiPM) Cherenkov camera to be flown on a scientific balloon. We
demonstrate this new technique to measure EAS at the PeV energy scale using devices suitable for
future space missions such as Terzina and the Probe of Extreme Multi-Messenger Astrophysics
(POEMMA). \SPB{}, launched from W\={a}naka, New Zealand, in May 2023, was terminated unexpectedly
after less than $37$~hours, well short of its planned duration. However, several hours of scientific
data were acquired in the flight. During the balloon's descent near the end of the flight, the \CT{}
was pointed above the Earth's limb for about three-quarters of an hour while at $22$~km altitude.
During this time, the detector accumulated ${\sim}33$~min of live time for the observation of
PeV-scale cosmic rays. An end-to-end simulation of $9.17\times10^{6}$ throws of cosmic-ray EAS gave
an estimated effective aperture of $\langle \AOm\rangle = 0.52\pm0.03$~km$^2$\,sr at $100$~PeV. The
weighted mean of the published all-particle cosmic-ray spectra at this aperture yields an
expectation of $6.4$ events. A search of the data results in five candidate cosmic ray events.
Interpreted as a signal measurement, the five events give a cosmic ray flux
$E^3J(E)=(2.9^{+1.6}_{-1.3}\,\mathrm{(stat)}\,^{+0.7}_{-0.6}\,\mathrm{(sys)})
\times10^{6}$~GeV$^2$\,m$^{-2}$\,s$^{-1}$\,sr$^{-1}$ at an energy of $7.8$~PeV, consistent within
statistical uncertainty with the mean flux value measured by ground-based experiments of
$(3.68\pm0.11)\times10^{6}$~GeV$^2$\,m$^{-2}$\,s$^{-1}$\,sr$^{-1}$ at the same energy. This
measurement of cosmic ray events from a half-hour observation is the first demonstration of the
suborbital EAS Cherenkov detection technique.
\end{abstract}

\maketitle

\section{Introduction}
\label{sec:intro}

The energy spectrum and composition of cosmic rays are key tracers of the physics of their sources;
as such, measurements of these observables have a long history
\cite{Gaisser:2016uoy,Kampert:2012mx,Kampert_2012}. Direct detection of cosmic rays by space-based
and balloon-borne instruments is only possible up to a few hundred TeV
\cite{Kachelriess:2019oqu,Albrecht:2021cxw} because the steeply falling cosmic-ray energy spectrum
yields rates of $\sim 1$ cosmic-ray/m$^2$/year around a PeV. Cosmic rays come from galactic and
extragalactic sources, which define both the all-particle spectrum and the nuclear composition. The
all-particle cosmic-ray energy spectrum steepens near $3$~PeV, the so-called cosmic-ray ``knee''
\cite[see e.g.,][]{Kachelriess:2019oqu}. Recent results from LHAASO-KM2A \cite{LHAASOknee} place the
break at $3.67\pm0.05\pm0.15$~PeV, with the spectral index falling from $-2.741$ to $-3.128$ across
the break. The cosmic-ray knee is thought to mark the beginning of an evolution of the composition
from the galactic source population to the extragalactic~\cite{COLEMAN2023102819}. This transition
is complete below $8$~EeV, the energy at which the Pierre Auger Observatory measures a significant
dipole anisotropy in the arrival directions, with the direction of the dipole strongly favoring
extragalactic origins~\cite{PierreAuger:2017pzq}. Current cosmic-ray measurements at energies above
the knee come almost entirely from ground-based arrays, such as the Pierre Auger
Observatory~\cite{auger}, LHAASO-KM2A \cite{LHAASOknee}, KASCADE-Grande
\cite{KASCADEGrande:2011kpw}, the Telescope Array and TALE \cite{TALE2018} and IceCube-IceTop
\cite{IceTop2019}, which sample cosmic-ray-initiated extensive air showers (EASs) that reach the
ground. These ground-based arrays are limited in exposure mainly by their instrumented area.

A new method for observing cosmic rays is to search for Cherenkov light from their EAS. For cosmic
rays with near-horizontal trajectories that develop high in the atmosphere, this Cherenkov light is
strongly beamed into a narrow cone around the shower axis. Due to these cosmic-ray trajectories, the
Cherenkov light would only be visible to a high-altitude observer looking toward the Earth's
limb~\cite{PhysRevD.104.063029}. For such an observer, the path length to the shower is $\sim$
hundreds of kilometers while the slant depth could be $\lesssim$ 1000 g/cm$^2$; as such, even a
modest telescope flying at high altitudes can view showers over areas that are comparable to even
the largest ground arrays. The energy threshold for detection is set in part by the intensity of the
Cherenkov beam. For the balloon-borne detectors considered in Ref.~\cite{PhysRevD.104.063029}, the
energy threshold is ${\gtrsim}$ 1~PeV, providing access to the so far sparsely-observed cosmic ray
knee region and above. The same telescope can be pointed below the Earth's limb to search for
upward-going EASs from Earth-emergent tau neutrinos that interact in the Earth
\cite{Cummings:2020ycz,Reno:2019jtr}.

Three future observatories are designed to observe EASs using the Cherenkov technique. The Probe of
Extreme Multi-Messenger Astrophysics (POEMMA) would fly two satellites carrying Cherenkov cameras,
tilting to follow up transient astrophysical events through searches for coincident tau
neutrinos~\cite{POEMMA}. Terzina~\cite{ICRC:2025awc}, a telescope on board the
NUSES~\cite{NUSES:2025cdl} space mission, will serve as a pathfinder for space-based EAS Cherenkov
detectors. Another pathfinder project is the balloon-borne POEMMA-Balloon with Radio (PBR), which
will fly a $1.1$~m telescope with a hybrid focal surface and a radio instrument on board a
super-pressure balloon. PBR is scheduled to launch from W\={a}naka, New Zealand, in 2028. One of its
science goals is to conduct coincident detections of high-altitude nearly horizontal air showers
above $0.5$~PeV in optical and in radio~\cite{PBR}.

A precursor to PBR, the Extreme Universe Space Observatory on a Super Pressure Balloon 2
(EUSO-SPB2), was launched from W\={a}naka in May 2023. The latest in a series of balloon-borne
pathfinders for the Joint Exploratory Missions for Extreme Universe Space Observatory (JEM-EUSO)
program~\cite{EUSO-Balloon,SPB1, ICRC2025Plebaniak}, it carried a nadir-pointing fluorescence
telescope~\cite{ADAMS2025103046} as well as the first silicon-photomultiplier Cherenkov camera flown
at scientific balloon altitude~\cite{Trinity}. Using this Cherenkov camera, EUSO-SPB2 conducted
observations of high-altitude nearly horizontal cosmic rays
\cite{SPB2Mission,Gazda:2024oxc,RomeroMatamala:2024czo,Heibges:2025ckg}. Unfortunately, the mission
was terminated after less than $37$~hours due to a leak in the balloon~\cite{SPB2Mission}.

During its second night afloat, the \CT{} was pointed above the limb for about 45 minutes in order
to observe cosmic rays. In this paper, we report on the cosmic-ray measurements provided by data
taken by the \CT{} during this period. Section~\ref{sec:instrument} describes the instrument and the
observation. Section~\ref{sec:acceptance} gives the effective aperture of the telescope for
high-altitude horizontal showers from an end-to-end simulation of the optics, the sensors, and the
trigger. Section~\ref{sec:search} presents the event search which yielded five events.
Section~\ref{sec:flux} provides an interpretation of this count as a flux averaged over the energy
interval of $2.5$--$26$~PeV, which is consistent with ground-based measurements of the same energy
band
\cite{ARGOYBJ2016,EASTOP1999,IceTop2019,KASCADEGrande2015,LHAASOknee,SPHERE2015,TALE2018,Tunka2020}.
Section~\ref{sec:conclusions} contains our conclusions. The appendixes provide detailed discussions
of the acceptance calculation, the impact of clouds on the acceptance, the response of the system to
\emph{in situ} calibration, and details of the trigger threshold.

Parts of the analysis and plotting code used in this work were written and run with assistance from
the \emph{generative AI} tool Claude Code (Anthropic, models Claude Opus~5 and~5.5) under the
direction of the authors, and verified against independent calculations.

\section{Instrument and observations}
\label{sec:instrument}

\subsection{The \CT{}}
\label{sec:ct}

EUSO-SPB2 carried two telescopes. The \FT{} looked at the nadir for the fluorescence light of
extensive air showers above ${\sim}10^{9}$~GeV~\cite{ADAMS2025103046}; the \CT{} looked toward the
Earth's limb for the beamed Cherenkov light of extensive air showers about three orders of magnitude
lower in energy. The mission and payload as a whole are described in Ref.~\cite{SPB2Mission}, and
the camera and its readout in Ref.~\cite{Trinity}. The instrument details relevant to this article
are described briefly and are collated in Table~\ref{tab:ct}.

The \CT{} features a modified Schmidt design with a $1$~m entrance pupil and a mirror made of four
spherically shaped segments. For focusing purposes, the four segments are grouped into two diagonal
pairs. The two pairs focus parallel light onto two spots that are separated horizontally by $12$~mm
on the focal plane. The separation distance is the equivalent of two pixel widths or $0.8^\circ$ on
the sky~\cite{SPB2Mission}. The instrument therefore forms \emph{two} images of any distant source,
side by side in the same row of pixels. In contrast, a charged particle that deposits energy
directly in a sensor is recorded once. In Secs.~\ref{sec:acceptance} and~\ref{sec:search} this
bifocal discrimination is used in the simulation and in the flight data analysis.

The camera at the focus of the bifocal telescope features a $32\times16$ array of $512$
silicon-photomultiplier (SiPM) pixels fabricated from $32$ matrices of $4\times4$
pixels~\cite{Trinity}. With this configuration, the camera field of view covers a
$12.8^\circ\times6.4^\circ$ area, and each $6$~mm pixel subtends $0.4^\circ$. Sixteen pixels are
read by two eMUSIC (Multiple Use Silicon Photomultiplier Integrated Circuit) application-specific
integrated circuits (ASICs) of eight channels each. An SiPM matrix contains two ASICs with an
individual ASIC covering a $2\times4$ pixel segment of the focal plane. This layout is relevant in
two ways. The hardware trigger is a coincidence between neighboring ASICs, and as discussed in
Sec.~\ref{sec:pathology}, the dominant instrumental backgrounds in flight appear to be correlated
with SiPM matrices rather than with anything outside of the telescope.

Signals are digitized by a system based on the AGET (ASIC for General Electronics for Time
Projection Chambers) chip at 12-bit resolution. Sampling at a rate of $100$~megasamples per second,
the chip records $512$ samples (a $5.12$~\si{\micro\second} trace) for every channel on every
trigger~\cite{Trinity}. The response is roughly linear up to about $300$~photoelectrons ($\pe$),
above which the front end saturates~\cite{Trinity}. A cooling loop was used to maintain the
temperatures of the sensors at close to $0^\circ$C. The telescope's elevation was steerable from
$+0.2^\circ$ to $-10.1^\circ$ relative to horizontal~\cite{SPB2Mission}, which allowed it to be
pointed above the limb for the observation reported here.

\begin{table}[t]
\caption{\label{tab:ct}Properties of the \SPB{} \CT{}. See Refs.~\cite{Trinity,SPB2Mission} for the
full description.}
\begin{ruledtabular}
\begin{tabular}{ll}
optics            & modified Schmidt, $1$~m entrance pupil \\
mirror            & four spherical segments, $1.6$~m radius \\
bifocal spots     & $12$~mm apart $=$ two pixels $= 0.8^\circ$ \\
field of view     & $12.8^\circ$ (horizontal) $\times$ $6.4^\circ$ (vertical) \\
camera            & $512$ pixels, $32\times16$, in $32$ matrices \\
sensor            & Hamamatsu S14521-6050AN \\
pixel             & $6$~mm, $0.4^\circ\times0.4^\circ$ \\
front end         & eMUSIC, $8$ channels per ASIC \\
digitizer         & AGET, $100$~MS/s, $12$ bit, $512$ samples \\
trigger           & coincidence between neighboring ASICs \\
elevation range   & $+0.2^\circ$ to $-10.1^\circ$ from horizontal \\
\end{tabular}
\end{ruledtabular}
\end{table}

\subsection{The above-the-limb observation}
\label{sec:obs}

EUSO-SPB2 was launched from W\={a}naka, New Zealand, on 2023 May 13 at 00:02~UTC as a NASA Balloon
Program Office Mission of Opportunity. After the balloon developed a leak, the flight was terminated
over the Pacific Ocean on 2023 May 14 at 12:54~UTC, after 36~h~52~min aloft~\cite{SPB2Mission}. The
first night was primarily devoted to commissioning. The observations used here were made on the
second night while the payload was losing altitude.

\begin{figure}[t]
\includegraphics[width=\columnwidth]{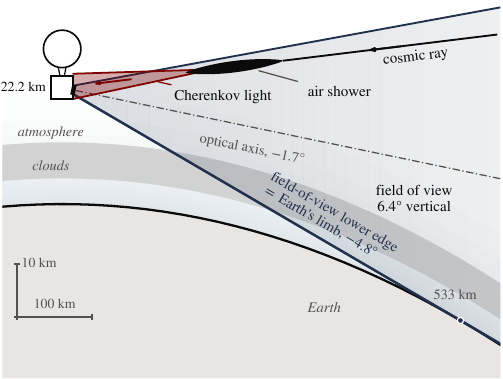}
\caption{\label{fig:geom}The observing geometry. At an altitude of $22.2$~km, the telescope points
$1.7^\circ$ below horizontal, so that the lower edge of its $6.4^\circ$ vertical field of view lies
along the limb. Also depicted is a cosmic ray arriving nearly horizontally and developing an air
shower high in the atmosphere. Cherenkov light beamed forward along the shower axis reaches the
telescope aperture. The shower drawn is at the nominal range and altitude of the simulation. The
curved gray band represents the cloud layer, $4.9$--$11.8$~km in altitude, at the time of
observation (Appendix~\ref{app:clouds}). The vertical scale is expanded sevenfold relative to the
horizontal scale; angles as drawn appear larger than their labeled values. The visualization was
produced with AI assistance (Claude Opus~5).}
\end{figure}

The analysis presented in this article is focused on the ${\sim}45$~minute window during which the
\CT{} was pointed above the limb, where it is sensitive to the direct Cherenkov light emitted by
cosmic-ray air showers~\cite{PhysRevD.104.063029}. Throughout that time window the optical axis
pointed $-1.7^\circ\pm0.1^\circ$ relative to horizontal~\cite{Heibges:2025ckg}. The gondola altitude
was between $22.7$ and $22.0$~km at which the Earth's limb is $\sim 4.8^\circ$ below horizontal;
therefore, the telescope was looking $3.1^\circ$ above the limb. Figure~\ref{fig:geom} illustrates
this geometry. The telescope's elevation angle did not change within this observation time window,
and the telescope's azimuth angle was held at $89.4^\circ\pm 1.0^\circ$ with no measurable
drift~\cite{Heibges:2025ckg}.

Data were taken in acquisition intervals of about $106$~s, restarted every $2$~min. The live time is
calculated from the trigger-board counters. While trigger thresholds were being varied, the trigger
rate reached tens of kHz. This resulted in periods of buffer saturation at the start and end of the
observation window. These periods are not considered in this analysis. The remaining window yields
$2004.99$~s ($33.4$~min) of live time, live for ${\sim}99.6\%$ of each $106$~s acquisition interval.

As the payload remains on the ocean floor, data could only reach the ground by flight telemetry.
This was one of the first NASA long-duration balloon flights to utilize Starlink terminals along
with the legacy Tracking and Data Relay Satellite System (TDRSS) telemetry. The data analysis
reported here is possible because the low-Earth-orbit Starlink link returned two orders of magnitude
more data than the TDRSS telemetry~\cite{SPB2Mission}.

An additional ${\sim}6$~minutes of data were recorded during the observation window but were not
downlinked in time. The trigger-board counter values show that the instrument was healthy throughout
these 6 minutes, so this gap represents a loss of good observing time rather than a bad data period.
These data are simply absent. The corresponding time periods are therefore excluded from the live
time calculation and the analysis that follows.

\begin{figure}[t]
\includegraphics[width=\columnwidth]{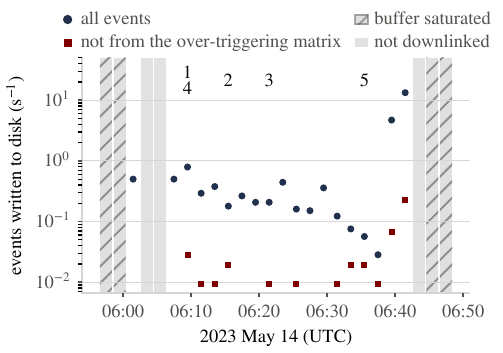}
\caption{\label{fig:rate}Events written to disk per second in each acquisition interval of the
observation window. Circles denote all events and squares denote only those events that were not
triggered by the over-triggering SiPM matrix identified in Sec.~\ref{sec:pathology}. The numbers
mark the acquisitions that recorded the five cosmic-ray candidates of Table~\ref{tab:cands}. The
analysis uses every unshaded acquisition interval. Hatched bands mark the buffer-saturated
acquisitions. Gray bands mark acquisitions that were recorded but never reached the ground. A
logarithmic axis cannot show zero, so an acquisition in which every event came from the
over-triggering matrix has a circle and no square.}
\end{figure}

\subsection{Instrumental artifacts}
\label{sec:pathology}

\begin{figure}[t]
\includegraphics[width=\columnwidth]{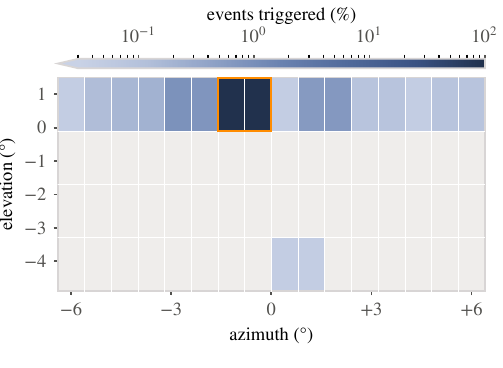}
\caption{\label{fig:trigmap}Distribution across the focal plane of triggering eMUSIC chips. The
percentage of above-the-limb events triggered by each chip is mapped onto the $32\times16$ focal
plane; each chip covers a $2\times4$ pixel patch and both members of a pair are counted. White lines
mark the chip boundaries, the box outlined with a thick orange line marks the dominant pair, and
gray chips never triggered. The color scale is logarithmic. Almost all triggers come from the matrix
row highest above the limb which holds the dominant pair (Sec.~\ref{sec:pathology}). It is also
where most simulated showers trigger (Appendix~\ref{sec:elevation}).}
\end{figure}

Figure~\ref{fig:rate} shows the observation window, acquisition by acquisition. The event rate
written to disk for each acquisition interval of $106$~s is shown with a dark blue dot. Most of the
events recorded are not showers but are due to an instrumental artifact. The distribution of
triggering eMUSIC chips on the focal plane, as mapped onto the sky, is shown in
Fig.~\ref{fig:trigmap}. Once the buffer-saturated periods are removed (hatched bands in
Fig.~\ref{fig:rate}), $98\%$ of the events were triggered by a \emph{single} pair of adjacent chips,
one $4\times4$ SiPM matrix out of $32$ SiPM matrices. Only $18$ of the $64$ chips ever triggered at
all.

The concentration of 98\%\ of the events in a single SiPM matrix is what identifies the population
as an instrumental artifact. A previous balloon flight found that the airglow depends strongly on
elevation~\cite{nightglow}, not azimuth. Therefore a signal consistent with an optical origin will
appear in the matrix row across the field of view. The airglow alone will not trigger a single
matrix within the row. The over-triggering matrix is outlined in orange in Fig.~\ref{fig:trigmap}.

A second indication of instrumental artifacts is when the whole $4\times4$ matrix responds as a
unit. Signals recorded in every channel of a single matrix, with the boundary of the illuminated
region falling exactly on the matrix edge, are inconsistent with an optical image. An optical image
should produce a signal only in the pixels that were illuminated.

Both signatures are discarded by the event selection described in Sec.~\ref{sec:cuts}. The
over-triggering matrix is masked in the event selection and the simulated acceptance
(Appendix~\ref{sec:mask}). The red squares in Fig.~\ref{fig:rate} show the recorded event rate after
the masked region is excluded (application of requirement~2 described below). The red squares
aligned with $10^{-2}$ s$^{-1}$ in Fig.~\ref{fig:rate} represent runs with only a single event not
from the over-triggering matrix.

\section{Simulated acceptance}
\label{sec:acceptance}

\subsection{Method}
\label{sec:mc-method}

A library of simulated extensive air showers from proton, helium, oxygen and iron primary particles
was generated using the \textsc{corsika}~7.7550~\cite{Heck:1998vt} software package. Within that
framework the \textsc{epos-lhc}~\cite{Pierog:2013ria} hadronic interaction model was used for all
primary particles and for secondary particles above $80$~GeV. For lower-energy secondary particles
the \textsc{fluka}~\cite{Bohlen:2014buj,Ahdida:2022gjl} hadronic interaction model was used. The
simulated showers are generated traveling in a direction tangential to the Earth with a closest
approach of sea level. The simulated showers are thrown repeatedly at the telescope from sampled
directions and core positions. The fraction of throws that pass the trigger conditions yields the
aperture, similar to the method used for the \FT{} analysis~\cite{Filippatos:2021b5}.

Each trial (throw) of the Monte Carlo is simulated end-to-end in the
EUSO-\Offline\cite{euso-offline} simulation package as follows. Cherenkov light from the shower is
calculated and propagated through the atmosphere. Light is then ray-traced through the telescope
using \textsc{Geant4}~11.1.3~\cite{GEANT4:2002zbu,Allison:2016lfl}. Photoelectrons are produced in
the sensors, followed by electronics simulation and the coincidence trigger applied to the digitized
traces. The night-sky background is included as $\pe$ added to the electronics simulation as
Poisson-fluctuated background with an average per-pixel rate of
180~MHz~\cite{RomeroMatamala:2024czo}.

The event selection requires a minimum of $50$~$\pe$ in each pixel of a bifocal pair in a single
$10$~ns bin. The $\pe$ threshold was set as described in Appendix~\ref{app:accidental}. The full
event selection described in Sec.~\ref{sec:cuts} is applied to the simulated events.
Table~\ref{tab:aperture} reports the aperture after selection cuts are applied.

The simulation configuration follows the flight path and instrument pointing, with the gondola at
$22.2$~km altitude and the \CT{} optical axis $1.7^\circ$ below horizontal. Shower cores are thrown
on a plane lying $190$~km from the detector, transverse to the optical axis. The plane and the
direction window are sized for each cosmic-ray energy bin to contain its triggering showers. The
Monte Carlo throwing plane is $A_{\rm p}=1526$--$2708$~km$^2$ in area, and the direction window
covers $83.2^\circ$--$93.0^\circ$ in zenith at most and $\pm7.1^\circ$ to $\pm10.1^\circ$ in azimuth
about the optical axis. These $0.022$--$0.060$~sr windows are wider than the \CT{} field of view,
enabling the camera to capture photons from the Cherenkov cone and tail of the photon distribution.
The geometric aperture of the simulation is $A_{\rm p}\Omega=34$--$163$~km$^2$\,sr. The energy
ladder of cosmic-ray protons, helium, oxygen and iron runs from $10^{5.75}$ to $10^{8}$~GeV in steps
of $0.25$ in $\log_{10}E$.

The simulated atmosphere is the dry U.S. Standard Atmosphere 1976~\cite{US76}. Rayleigh scattering
is computed for a depolarization factor of $0.03$~\cite{Bucholtz1995}. The ozone absorption is
computed using the EUSO-\Offline default profile which is the 2000--2012 mean profile measured at
Hilo, Hawaii~\cite{euso-offline}. The background aerosol in the model used is distributed
exponentially in height with a $3$~km scale height and has a total vertical optical depth of $0.05$,
independent of wavelength.

Clouds were present during the observations. The cloud coverage is extracted from Modern-Era
Retrospective Analysis for Research and Applications, Version 2 (MERRA-2)
data~\cite{MERRA2,MERRA2cld}. The median cloud top height was $12$~km and the median column optical
depth was $\tau = 9$ in the field of view. Appendix~\ref{app:clouds} has details of the
characterization of the clouds and how the clouds are implemented in the simulation. For
computational simplicity, the vertical profile of ``aerosol" optical depth carries the background
aerosol and the cloud layer. This profile is applied in transporting every Cherenkov photon along
its slant path.

The detector simulation then runs on the surviving photons. For each primary, ${\sim}100$ showers
per energy bin are used to generate $300$--$4500$ throws per shower, the most at the lowest
energies. This is achieved by applying the longitudinal profile (number of charged particles per
atmospheric depth) to a range of shower trajectories corresponding to the geometry described above.
Overall, $9.17\times10^{6}$ throws of the Monte Carlo are used to simulate the effective aperture.
Appendix~\ref{app:acceptance} gives details of the treatment of photoelectrons and of the bifocal
optics, the focal-plane mask, and the interpolation of the aperture between energy bins.

\subsection{Aperture}
\label{sec:aperture}

The effective aperture at each energy follows from the fraction of those throws that trigger,
\begin{equation}
  \avgAOm \;=\; \frac{A_{\rm p}\,\Omega}{N_{\rm thrown}(E)}\sum_{i\,\in\,{\rm trig}}
  \left|\hat{u}_i\cdot\hat{n}\right| ,
  \label{eq:aperture}
\end{equation}
where $A_{\rm p}$ is the area of the generation plane, $\Omega$ is the solid angle of the direction
window, $\hat{u}_i$ is the axis of triggered throw $i$ and $\hat{n}$ is the normal to the plane.
Directions are sampled uniformly in solid angle, so each triggered throw is weighted by its
projection onto the plane.

Table~\ref{tab:aperture} gives the result of Eq.~\eqref{eq:aperture}. The aperture rises by four
orders of magnitude between $10^{5.75}$~GeV and $10^{8}$~GeV. The radius of the Cherenkov light pool
incident on the plane transverse to the shower axis grows from $0.10$~km to $4.5$~km across the same
energy range, which is the geometric origin of the rise.

\begin{table}[b]
\caption{\label{tab:aperture}Effective aperture of the \CT{} determined from $9.17\times10^{6}$
Monte Carlo throws. The aperture is the mean of those for protons, helium, oxygen and iron (a
composition of $25\%$ each), and the throws and triggers are the sums over the four. Errors include
shower-to-shower variations.}
\begin{ruledtabular}
\begin{tabular}{ccccrS[table-format=3.3(2)]}
$\log_{10}$ & $A_{\rm p}$ & $\Omega$ & throws & triggers & \multicolumn{1}{c}{$\avgAOm$} \\
$(E/\mathrm{GeV})$ & (km$^2$) & (msr) & & & \multicolumn{1}{c}{($10^{-3}$\,km$^2$\,sr)} \\
\colrule
 5.75 & 1526 & 22.3 & $1.78\times10^{6}$ & 2 & 0.039(28) \\
 6.00 & 1526 & 22.3 & $1.60\times10^{6}$ & 2 & 0.042(30) \\
 6.25 & 1761 & 25.2 & $1.80\times10^{6}$ & 23 & 0.57(13) \\
 6.50 & 1874 & 29.8 & $1.72\times10^{6}$ & 83 & 2.68(30) \\
 6.75 & 1874 & 32.8 & $8.40\times10^{5}$ & 104 & 7.58(78) \\
 7.00 & 2029 & 38.5 & $4.80\times10^{5}$ & 182 & 29.5(22) \\
 7.25 & 2147 & 42.7 & $4.00\times10^{5}$ & 274 & 62.6(38) \\
 7.50 & 2350 & 50.0 & $2.40\times10^{5}$ & 287 & 139.9(84) \\
 7.75 & 2708 & 59.2 & $2.00\times10^{5}$ & 350 & 280(15) \\
 8.00 & 2708 & 60.2 & $1.20\times10^{5}$ & 386 & 522(28) \\
\end{tabular}
\end{ruledtabular}
\end{table}

\subsection{Systematic uncertainties on the acceptance}
\label{sec:mc-sys}

\paragraph*{Primaries.} The aperture corresponds to an equal mix of protons, helium, oxygen and
iron, each thrown directly (Appendix~\ref{sec:composition}). The composition at these energies is
not known precisely. Weighting each of the four particle-specific apertures instead by the
compositions of a range of models and measurements, such as those of Lv \emph{et al.}~\cite{Lv2025},
H3a~\cite{Gaisser2012H3a}, GST~\cite{GST2013} and IceCube/IceTop~\cite{IceTop2019}, introduces the
systematic uncertainty due to primary composition (Sec.~\ref{sec:flux-sys}).

\paragraph*{Clouds.} The MERRA-2 reanalysis places the cloud top on a pressure grid of $1.4$~km
spacing. The simulated cloud deck is uniform whereas the real one was broken. Moving the cloud top
by one level of the pressure grid, $1.4$~km, does not change the inferred flux, because none of the
triggering light is emitted below $15.7$~km.

\paragraph*{Other uncertainties.} The atmospheric and aerosol models, the mirror reflectivity and
point-spread function, and the photon detection efficiency and its temperature dependence are not
varied here because we rely on measured values. The uncertainties in these measured values are small
enough that they would not affect the final result significantly. Energies above $10^{8}$~GeV would
increase the event rate by $2.4\%$ when folded with the cosmic-ray spectrum, as estimated from
proton-only throws. The modeling of the deflection of the shower's electrons and positrons in the
geomagnetic field relies on approximations that introduce additional uncertainty
(Appendix~\ref{sec:bfield}); its effect is given in Sec.~\ref{sec:flux-sys}.

\section{Event search}
\label{sec:search}

\subsection{Selection}
\label{sec:cuts}

The event search relies on the bifocal property of the optics (Sec.~\ref{sec:ct}). Four requirements
are applied, in the order given below, to the $4309$ events recorded in the above-the-limb
observation window:

\begin{enumerate}
  \item discard the buffer-saturated periods (Sec.~\ref{sec:obs});
  \item discard events triggered by the over-triggering matrix identified in
        Sec.~\ref{sec:pathology};
  \item discard events in which a $4\times4$ matrix is fully lit with each of its $16$ pixels
        exceeding the 50~$\pe$ threshold;
  \item require a \emph{bifocal coincidence}, with two pixels two columns apart in the same row,
        both above the 50~$\pe$ threshold in the \emph{same} $10$~ns sample.
\end{enumerate}

The $50$~$\pe$ threshold is the same threshold used in the simulation of the effective aperture
(Sec.~\ref{sec:mc-method}). Requirements~2 and~3 remove the two instrumental signatures identified
in Sec.~\ref{sec:pathology}. Table~\ref{tab:cuts} shows the effects of the selection criteria in
sequence. Five cosmic-ray event candidates survive.

\begin{table}[t]
\caption{\label{tab:cuts}Event selection, in the order applied, to the events recorded during the
above-the-limb observation period.}
\begin{ruledtabular}
\begin{tabular}{lr}
 & events \\
\colrule
Total recorded during the observation window                   & 4309 \\
1\quad After removing the buffer-saturated periods & 2412 \\
2\quad After removing the over-triggering matrix & 46 \\
3\quad After removing fully lit matrices         & 36 \\
4\quad After requiring bifocal coincidence in one time bin    & \textbf{5} \\
\end{tabular}
\end{ruledtabular}
\end{table}

\subsection{The five cosmic-ray candidates}
\label{sec:candidates}

\begin{figure*}[t]
\includegraphics[width=\textwidth]{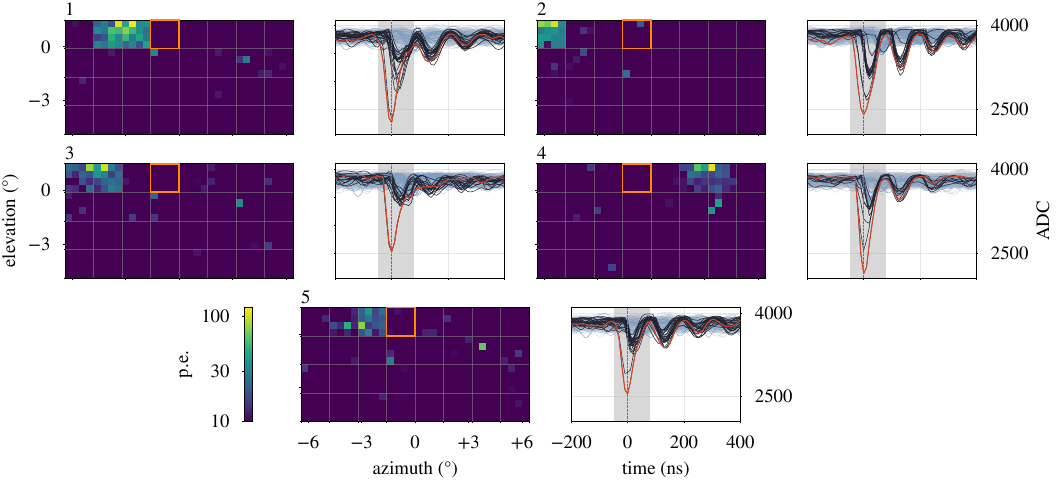}
\caption{\label{fig:cands}The five cosmic-ray event candidates, numbered in order of descending
brightness in the weaker pixel of the coincident pair. For each, the camera image and the ADC traces
of all $512$ pixels are shown with the same axis scales. The red trace is the brightest pixel, and
times are relative to its peak. The orange square on the camera panel marks the over-triggering
matrix responsible for the artificial triggers identified in Sec.~\ref{sec:pathology}.}
\end{figure*}

The five surviving events are shown in Fig.~\ref{fig:cands}. The mask of the over-triggering matrix
is shown in orange in the camera image. For each candidate, the raw analog-to-digital converter
(ADC) value as a function of time in ns relative to the peak of the brightest pixel is plotted for
each of the 512 pixels in the camera. The damped ringing that follows each pulse is an effect of the
digitizer.

The ADC traces are converted to $\pe$ with calibration constants that include a correction for the
sensor temperature. The response of the \CT{} to its calibrated health LEDs (HLEDs, described in
Appendix~\ref{app:hled}) shows that bright pulses are stretched in time, so for bright signals, the
conversion to $\pe$ is made on the pulse integral. At the lower signal levels of the background, the
conversion is made on the pulse amplitude. The HLEDs provided a sequence of fast flashes at five
light levels every run throughout this observation and confirmed the stability of the camera over
that period.

Table~\ref{tab:cands} collects the $\pe$ values for the two pixels of each event's brightest
coincident pair, ordered by brightness. The five pairs each contain a pixel with a minimum signal
$1.0$ to $2.1$ times the 50~$\pe$ threshold.

\begin{table}[t]
\caption{\label{tab:cands}The coincident bifocal pair of each candidate with the signal in each of
the two triggering pixels in the $10$~ns bin, their ratio (weaker to brighter), and the position of
the pair on the camera. All five pairs fall in the highest elevation matrix row.}
\begin{ruledtabular}
\begin{tabular}{cccccc}
 & \multicolumn{2}{c}{pair signal ($\pe$)} & & & \\
candidate & weaker & brighter & ratio & columns & pixel row \\
\colrule
1 & 105.7 & 112.7 & 0.94 & 22, 24 & 0 \\
2 &  87.8 & 102.1 & 0.86 & 29, 31 & 0 \\
3 &  86.9 & 108.7 & 0.80 & 26, 28 & 0 \\
4 &  63.4 & 116.1 & 0.55 &  7,  9 & 0 \\
5 &  50.6 &  81.2 & 0.62 & 23, 25 & 2 \\
\end{tabular}
\end{ruledtabular}
\end{table}

As Table~\ref{tab:cands} shows, the ratios of the two signals of the bifocal pairs are close to
unity. The mirror is split into two diagonal pairs of segments of equal area. This causes a point
source at infinity to divide its light evenly between the two images, and such a source should
arrive as two comparable signals in the camera. Two of the five bifocal pairs are equal to within
$14\%$ and the smallest ratio is $0.55$. Nothing in the selection enforces this, because
requirement~4 applies to the weaker pixel of the pair and is indifferent to the signal in the
brighter pixel. In principle, a population of chance pairings of one bright pixel with one marginal
neighbor would satisfy the selection criteria equally well; however, these types of chance pairings
do not match the candidate events.

\subsection{Discussion}
\label{sec:robustness}

The instrumental artifacts are removed by requirements~2 and~3 of the event selection, which discard
whole matrices firing as units and the over-triggering matrix responsible for most of the sample.
Together, they remove all but 5 of the $24$ events that pass requirement~4 alone. The flight was too
short to understand every possible source of signal in the camera, so these events are discarded
because their signals could not be attributed to light rather than to the instrument.

Chance coincidences are not the explanation. The accidental coincidence rate from both the
instrument and the night-sky background is measured from the recorded baselines rather than modeled,
and it falls by a decade every $2.6~\pe$, so at the candidates' pixel amplitudes of $51$--$106~\pe$,
fewer than $10^{-4}$ accidental coincidences are expected over the whole observation
(Appendix~\ref{app:accidental}).

The five candidates share a focal-plane matrix row with the instrumental artifacts discarded by
requirement~2. The concentration of events in this matrix row is consistent with the simulation
(Appendix~\ref{sec:elevation}). With a longer observation period, more events would have been
recorded, including events in an additional matrix row.

The same requirements are applied to the simulation. Requirements~2--4 are run on the simulated
events at the same thresholds. The aperture computed in Sec.~\ref{sec:acceptance} is the aperture
after selection criteria. The comparison made in Sec.~\ref{sec:flux} is therefore between a count
and an expectation computed with the same selection criteria.

\section{Flux}
\label{sec:flux}

In this work we use the five observed events to determine the normalization of the cosmic-ray flux.
Given an assumed shape of the incident cosmic-ray flux $J(E)=dN/dE$ (the differential all-particle
flux per unit energy, area, time and solid angle), the expected number of events $N_{\rm exp}$ in
the live time $T_{\rm live}=2004.99$~s is
\begin{eqnarray}
  N_{\rm exp} \;&=&\; T_{\rm live} \int \avgAOm\, J(E)\, dE
  \label{eq:fold}\\
  \nonumber
   \;&=&\; T_{\rm live}\int \frac{dR(E)}{dE}\, dE\,,
\end{eqnarray}
where $dR(E)/dE=\avgAOm\,J(E)$ is the expected event rate per unit energy. The assumed shape is
given in Sec.~\ref{sec:what}, the resulting expectation in Sec.~\ref{sec:rate}, and the
normalization the five events measure, $k=N_{\rm obs}/N_{\rm exp}$, in Sec.~\ref{sec:measurement}.

We quote this normalization at the decorrelation energy~\cite{Ackermann:2012kna,Nolan:2012ib}, which
is the logarithmic mean energy of the expected events,
\begin{equation}\label{eqs:decor}
    \ln E_{\rm d} = \frac{\int w(E)\,\ln E\,dE}{\int w(E)\,dE},
\end{equation}
with weight $w = \avgAOm\, J$. For an assumed power law of index $\gamma$, the flux inferred at
$E_{\rm d}$ is independent of $\gamma$ to first order.

\subsection{Reference spectrum}
\label{sec:what}

The assumed shape of the cosmic-ray spectrum is the weighted mean of the published all-particle
measurements. We include the eight ground-based experiments that quote a systematic uncertainty and
have data both above and below the decorrelation energy $E_{\rm d}$ (Sec.~\ref{sec:measurement}):
ARGO-YBJ~\cite{ARGOYBJ2016}, EAS-TOP~\cite{EASTOP1999}, IceTop~\cite{IceTop2019},
KASCADE-Grande~\cite{KASCADEGrande2015}, LHAASO-KM2A~\cite{LHAASOknee}, SPHERE-2~\cite{SPHERE2015},
TALE~\cite{TALE2018} and Tunka-133~\cite{Tunka2020}.

The experiments report their spectra with different energy binning. An experiment's systematic
uncertainty is correlated across its points and should not shrink with finer binning. In each bin of
width $0.1$ in $\log_{10}E$ the points $i$ of experiment $j$, with values $v_i=E_i^3J(E_i)$ and
statistical uncertainties $s_i$, are first combined into
\begin{equation}
  v_j=\frac{\sum_i v_i/s_i^2}{\sum_i 1/s_i^2}\,, \qquad
  \sigma_j^2=\frac{1}{\sum_i 1/s_i^2}+y_j^2\,,
  \label{eq:wmexp}
\end{equation}
where $y_j$ is the systematic uncertainty of experiment $j$ in that bin. Wherever at least three
experiments overlap, the mean and its uncertainty are
\begin{equation}
  \bar v=\frac{\sum_j v_j/\sigma_j^2}{\sum_j 1/\sigma_j^2}\,, \qquad
  \sigma_{\bar v}^2=\frac{1}{\sum_j 1/\sigma_j^2}\,.
  \label{eq:wm}
\end{equation}

Above $10^{8.85}$~GeV, where the measurements stop, the mean is continued as a power law of index
$-3.27$, and below $10^{6.05}$~GeV, where fewer than three measurements overlap, as a power law of
index $-2.81$, fitted from the lowest five bins; the lower extrapolation carries $2.4\%$ of the
expected rate and the upper none. At $E_{\rm d}=7.84\times10^{6}$~GeV the weighted mean is
$E^3J(E)=(3.68\pm0.11)\times10^{6}$~GeV$^2$\,m$^{-2}$\,s$^{-1}$\,sr$^{-1}$.

\subsection{Exposure and expected rate}
\label{sec:rate}

\begin{figure}[t]
\includegraphics[width=\columnwidth]{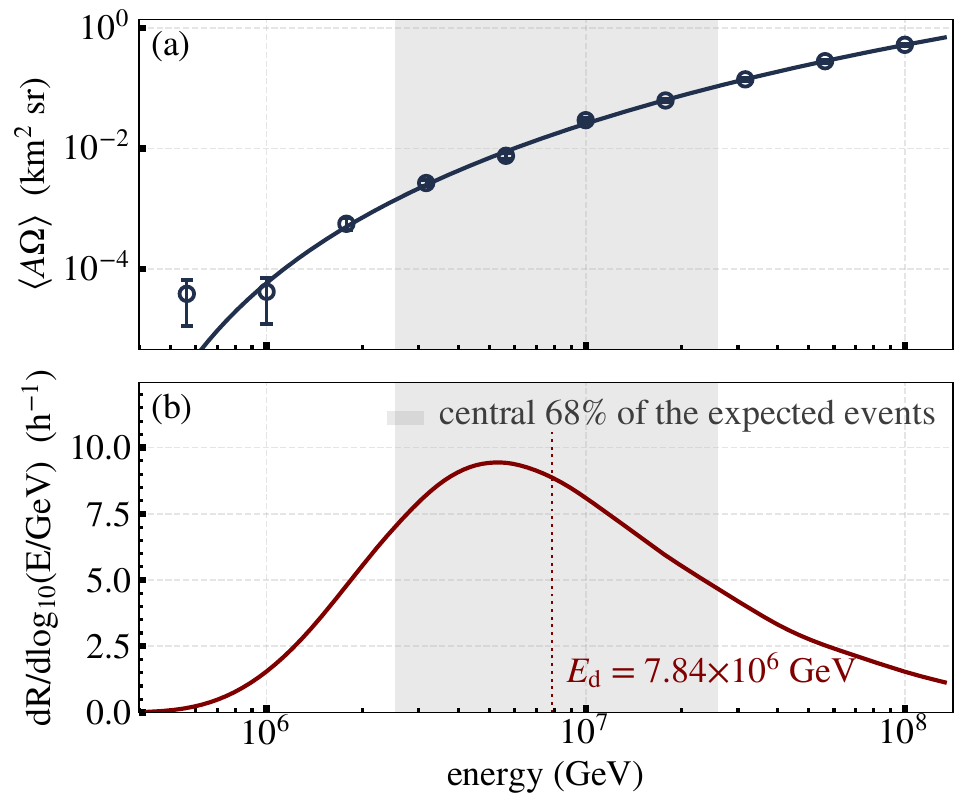}
\caption{\label{fig:band}Panel (a) shows the effective aperture $\avgAOm$ of
Table~\ref{tab:aperture} (points) and the saturating turn-on fitted to every rung (curve). Panel (b)
shows the expected differential event rate through the weighted mean of published spectra (see
text). The shaded band carries the central $68\%$ of the expected events,
$(0.25$--$2.6)\times10^{7}$~GeV, and the vertical line marks the decorrelation energy $E_{\rm d}$ at
which the flux is quoted.}
\end{figure}

The exposure is the aperture of Table~\ref{tab:aperture} times the $2004.99$~s of live time given in
Sec.~\ref{sec:obs}. With the weighted mean of the all-particle measurements and the effective
aperture, the expected cosmic-ray event rate is $11.6$~h$^{-1}$, so the expected number of events is
$N_{\rm exp}=6.4$, with $N_{\rm obs}=5$ observed. Figure~\ref{fig:band}(a) shows the effective
aperture, and Fig.~\ref{fig:band}(b) shows the differential rate $dR/d\lgE$, whose central $68\%$
lies between $2.5\times10^{6}$ and $2.6\times10^{7}$~GeV, indicated by the shaded band. The band
spans a relatively narrow energy range because the steeply falling cosmic-ray flux and the steeply
rising aperture overlap over about one order of magnitude in energy.

The aperture is interpolated by a saturating turn-on function fitted to every simulated energy rung
and integrated from $10^{5.625}$~GeV to $10^{8.125}$~GeV. Approximately $0.1\%$ of the calculated
rate lies below $10^{5.75}$~GeV and $1.4\%$ lies above $10^{8}$~GeV. The systematic uncertainty
associated with the fit and extrapolation, approximately $-0.2\%$, is discussed in
Appendix~\ref{sec:interp}.

\subsection{The measured normalization}
\label{sec:measurement}

\begin{figure*}[t]
\includegraphics[width=\textwidth]{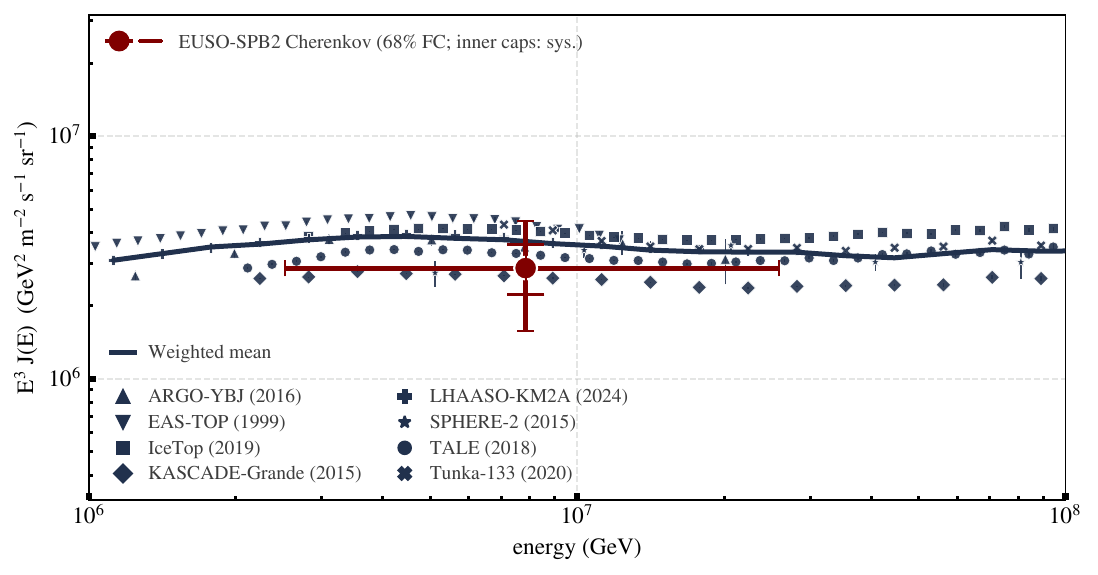}
\caption{\label{fig:flux}The measured normalization at the decorrelation energy, with the eight
published all-particle measurements and their weighted mean. The horizontal bar is the
$(0.25$--$2.6)\times10^{7}$~GeV exposure band of Fig.~\ref{fig:band}, not an uncertainty on the
energy. The error bar is computed using the Feldman--Cousins method, and the inner caps are the
systematics of Table~\ref{tab:sys} summed in quadrature. Only statistical errors are shown for the
individual measurements, often smaller than the markers.}
\end{figure*}

Running Eq.~\eqref{eq:fold} backwards with $N_{\rm obs}=5$ gives a scale with statistical and
systematic errors
\begin{equation}
  k \;\equiv\; N_{\rm obs}/N_{\rm exp} \;=\; 0.78\,^{+0.44}_{-0.35}\,^{+0.19}_{-0.17}
  \qquad (68\%)
\end{equation}
at the decorrelation energy $E_{\rm d}=7.84\times10^{6}$~GeV, or
\begin{equation}
  E_{\rm d}^3 J(E_{\rm d})
  \;=\; 2.9\,^{+1.6}_{-1.3}\,^{+0.7}_{-0.6}\times10^{6}\ \,
  \mathrm{GeV^2\,m^{-2}\,s^{-1}\,sr^{-1}}
\end{equation}
with statistical and systematic errors at the same energy. {The measurement is consistent with the
published spectra}, since $k=1$ lies inside the $68\%$ interval. Figure~\ref{fig:flux} illustrates
this result. It shows $E_{\rm d}^3 J(E_{\rm d})$ for the EUSO-SPB2 measurement and data from the
eight experiments.

The interval is computed using the Feldman--Cousins~\cite{FeldmanCousins} method with no background
subtraction. The $\pe$ threshold was determined by a data-driven analysis and set to eliminate
background events. The unified construction is used because both an interval and a limit are quoted
from these five events. For $n=5$ and background $b=0$ the $68\%$ interval on the mean is
$[2.75,\,7.81]$ events and the $90\%$ upper limit is $9.99$. Taking $b=0$, the upper bound is
conservative, because if some of the five events are instrumental, the true signal is smaller and
the limit tightens. The corresponding upper limit
\begin{equation}
  k \;<\; 1.6 \qquad (90\%\ \mathrm{CL})
\end{equation}
or
\begin{equation}
  E_{\rm d}^3 J(E_{\rm d})
  \;<\; 5.7\times10^{6}\ \,
  \mathrm{GeV^2\,m^{-2}\,s^{-1}\,sr^{-1}}
\end{equation}
holds whatever fraction of the five events is background, and is a more conservative estimate than
the flux scale.

The point is quoted at the decorrelation energy, not the median energy. That energy is
$7.84\times10^{6}$~GeV; the median of the expected events is $7.06\times10^{6}$~GeV.

Quoting at the median would import the assumed spectrum into the answer. Varying $\gamma$ from
$2.85$ to $3.24$, the range of the indices measured by the eight experiments over the exposure band,
moves the point by $\pm7\%$, against a counting error of $+56\%/{-45}\%$.

\subsection{Systematic uncertainties}
\label{sec:flux-sys}

Table~\ref{tab:sys} collects the estimated systematic uncertainties. The effect of the assumed
spectral index $\gamma$ of the cosmic-ray flux is discussed in Sec.~\ref{sec:measurement}, that of
the aperture interpolation in Appendix~\ref{sec:interp}, and the aperture Monte Carlo statistics are
the shower-to-shower errors of Table~\ref{tab:aperture}. As discussed in
Appendix~\ref{sec:composition}, the cosmic-ray primary composition introduces a systematic
uncertainty of $\pm5\%$. The treatment of the geomagnetic field introduces a systematic uncertainty
and is described in Appendix~\ref{sec:bfield}.

\begin{table}[t]
\caption{\label{tab:sys}Systematic uncertainties as a percentage of the measured flux, largest
first, with the counting statistics for comparison.}
\begin{ruledtabular}
\begin{tabular}{ll}
source & effect \\
\colrule
effective trigger threshold     & $+16\%/{-13}\%$ \\
aperture Monte Carlo statistics          & $\pm15\%$ \\
geomagnetic deflection & $+8\%/{-5}\%$ \\
assumed index, $\gamma=2.85$--$3.24$ & $\pm7\%$ \\
primary composition             & $\pm5\%$ \\
\dashcolrule
total systematic & $+25\%/{-22}\%$ \\
\dashcolrule
counting statistics, 5 events   & $+56\%/{-45}\%$ \\
\end{tabular}
\end{ruledtabular}
\end{table}

The largest systematic uncertainty comes from the effective trigger threshold. The simulation
applies the $50$~$\pe$ threshold uniformly across pixels, but the discriminator is set by a single
digital-to-analog converter (DAC) value common to every chip, with no per-channel equalization, so
the threshold in photoelectrons varies from pixel to pixel. For $95\%$ of the pixels the resulting
threshold lies between $45$ and $55$~$\pe$ (Appendix~\ref{app:accidental}). Re-scoring the simulated
aperture at these two thresholds, with the same interpolation, changes the expected number of events
by $+16\%/{-15}\%$ and the flux by $+16\%/{-13}\%$ (Table~\ref{tab:sys}).

\subsection{Comparison with ground-based measurements}
\label{sec:comparison}

Table~\ref{tab:compare} compares our result for the scale of the mean cosmic-ray flux with the
fluxes of each of the eight published measurements used to determine the mean.

\begin{table}[t]
\caption{\label{tab:compare}Measurements at $7.84\times10^{6}$~GeV, each as a scale on the weighted
mean of the published all-particle spectra. The uncertainties are those each measurement publishes
on $E^3J(E)$, not on its energy scale, and they and the weight each measurement carries in the mean
are taken over the exposure band of Fig.~\ref{fig:band}. The weight is a measurement's share, in
each bin of width $0.1$ in $\log_{10}E$ across the band, of the inverse squares of the absolute
total uncertainties, averaged over the ten bins. For this work the two columns are instead the
counting interval and the quadrature sum of Table~\ref{tab:sys}, without the counting statistics.}
\begin{ruledtabular}
\begin{tabular}{lcccc}
 & scale on & Stat. & Syst. & weight \\
 & the mean & (\%) & (\%) & (\%) \\
\colrule
& & & \\[-0.65em]
this work                               & 0.78 & $^{+56}_{-45}$ & \,$^{+25}_{-22}$ & --- \\
LHAASO-KM2A~\cite{LHAASOknee} & 1.01 & 0.5 & 3.4 & 71 \\
IceTop~\cite{IceTop2019}                & 1.11 & 0.1 & 9.1 & 9 \\
KASCADE-Grande~\cite{KASCADEGrande2015} & 0.71 & 0.5 & 15.0 & 7 \\
TALE~\cite{TALE2018}                    & 0.89 & 0.6 & 15.8 & 5 \\
EAS-TOP~\cite{EASTOP1999} & 1.18 & 1.4 & 10.0 & 4 \\
SPHERE-2~\cite{SPHERE2015} & 0.85 & 8.4 & 12.5 & 2 \\
ARGO-YBJ~\cite{ARGOYBJ2016} & 0.95 & 11.5 & 16.9 & 1 \\
Tunka-133~\cite{Tunka2020}              & 1.15 & 1.4 & 21.2 & 1 \\
\end{tabular}
\end{ruledtabular}
\end{table}

The $68\%$ confidence level interval for the EUSO-SPB2 measurement of $k$ spans $[0.43,\,1.21]$. It
overlaps the weighted mean of the eight experiments. Including both statistical and systematic
errors, our measurement overlaps all of the experiments. We note that the uncertainty of the
weighted mean of the experimental measurements at this energy is $2.9\%$. Seven of the eight
measurements lie in the upper error band of our result. Table~\ref{tab:compare} gives the relative
weights for the experiments. Almost three quarters of the weight rests on LHAASO-KM2A, and $7\%$ on
the lowest result (KASCADE-Grande). The spread of the data used to determine the mean, $k=0.71$ to
$1.18$, is far wider than the $2.9\%$ uncertainty.

It is worth noting that the other measurements disagree with each other by less than the EUSO-SPB2
measurement can resolve. The ratio of the highest to the lowest at $7.84\times10^{6}$~GeV, EAS-TOP
to KASCADE-Grande, is $1.65$. Energy scale uncertainties can potentially account for the spread in
the data shown in Fig.~\ref{fig:flux}. Our measurement is well inside the spread between these
mature experiments.

\section{Conclusions}
\label{sec:conclusions}

The \SPB{} \CT{}, the first silicon-photomultiplier Cherenkov camera flown at float altitude, was
pointed above the Earth's limb for ${\sim}45$~min on 2023 May 14, on the second night of a flight
that was terminated after less than $37$~hours due to a balloon leak.

An end-to-end simulation of $9.17\times10^{6}$ cosmic-ray air shower throws, propagated through the
atmosphere, the optics, the sensors and the trigger, and including the cloud cover present during
the observation period, gives an aperture for high-altitude horizontal air showers of
$\langle\AOm\rangle = 0.52\pm0.03$~km$^2$\,sr at $10^{8}$~GeV, assuming an equal mix of proton,
helium, oxygen and iron primaries. The expected event rate peaks inside the simulated energy range.
This allows for a measurement of the flux that is not very sensitive to the cosmic-ray flux below
$10^{5.75}$~GeV.

A cosmic-ray event search that relied on the bifocal optics yielded five candidate events, after the
removal of instrumental artifacts localized to a single pair of readout chips. The night-sky
background and other instrumental effects are eliminated by the 50~$\pe$ threshold. The observed
five events are consistent with $6.4$ events expected using a weighted mean of the published
all-particle cosmic-ray spectra. The central 68\%\ energy range of the expected events is
$(0.25$--$2.6)\times10^{7}$~GeV. The ratio of normalization of the cosmic-ray spectrum based on
these 5 events to the weighted mean spectrum is
$0.78^{+0.44}_{-0.35}\,\mathrm{(stat)}\,^{+0.19}_{-0.17}\,\mathrm{(sys)}$ at $7.84\times10^{6}$~GeV,
corresponding to a flux
$E^3J(E)=(2.9^{+1.6}_{-1.3}\,\mathrm{(stat)}\,^{+0.7}_{-0.6}\,\mathrm{(sys)})
\times10^{6}$~GeV$^2$\,m$^{-2}$\,s$^{-1}$\,sr$^{-1}$. In this work the five events are used to
measure only a normalization, at the average energy.

The results for the cosmic-ray flux normalization from EUSO-SPB2 establish that a high-altitude
Cherenkov telescope is an effective technique for observations. Half an hour of usable observation,
taken by a descending payload on a curtailed flight, was enough to produce a flux point consistent
with mature ground-based cosmic-ray experiments sensitive to the energy region of the knee. The
spread between the ground-based experiments is smaller than this measurement can resolve. The
limiting factor was the duration of the flight.

The payoff of a longer flight is scientifically and technically significant. A super-pressure
balloon launched from the same site weeks earlier carried SuperBIT for $45$ nights~\cite{SuperBIT}.
Planning for PBR is based on the expectation of at least 20 nights. At the rate expected for
EUSO-SPB2, about $12$ events per hour above the limb, one hour of such observation, on average, on
each of 20 nights would collect some $230$ events, $20$--$50$ in each quarter decade of energy
between $1$ and $25$~PeV. A lower energy threshold due to smaller pixels and redesigned electronics
would increase the statistics further, since the flux rises steeply toward lower energies. For the
aperture simulated here, a trigger threshold of $20$~$\pe$ rather than $50$~$\pe$ would raise the
expected rate about fourfold. With this increase in statistics, the systematic uncertainties
identified and estimated in this work would be expected to dominate. Data collected on a long flight
could be expected to constrain several of these systematics, including, for example, the effective
trigger threshold through threshold scans repeated over many nights, and the treatment of the
geomagnetic field including the effect of the direction of the shower relative to the field.

With its optical and radio channels observing the same showers, PBR aims to better constrain the
energy and geometry of each event~\cite{PBR}. Combined with increased statistics, this would allow a
measurement of the shape of the spectrum through the knee region rather than normalization alone as
presented here. Because the aperture near threshold depends strongly on the primary mass
(Appendix~\ref{sec:composition}), such data would also carry information on the composition in the
energy range where LHAASO-KM2A finds the mean logarithmic mass increasing~\cite{LHAASOknee}. POEMMA
will allow the same measurement techniques to be employed in orbit~\cite{POEMMA} with far greater
exposure.

\begin{acknowledgments}

The design and construction of EUSO-SPB2, carried out until 2022, were supported by NASA awards
80NSSC18K0246, 80NSSC18K0464, 80NSSC18K0473, 80NSSC18K0477 and 80NSSC19K0627 in the USA; by the
National Science Centre in Poland grant 2020/37/B/ST9/01821; and by the in-kind contributions of
RIKEN and of our Russian collaborators.

The flight and the subsequent data analysis were supported by NASA awards 80NSSC22K1488 and
80NSSC22K0426. Both phases were supported by the Italian Space Agency through the ASI–INFN agreement
EUSO-SPB2 n.~2021-8-HH.0 and its amendments and through the ASI–INAF agreement n.~2017-14-H.O, by
the Italian Ministry of Foreign Affairs and International Cooperation, and by the French space
agency CNES.

The simulations reported here used resources of the US National Energy Research Scientific Computing
Center (NERSC), a DOE Office of Science User Facility operated under Contract No.~DE-AC02-05CH11231.

We thank the NASA Balloon Program Office and the Columbia Scientific Balloon Facility for the
flight, and the ground crew at W\={a}naka Airport for their support during integration and launch.
We acknowledge the contributions of the JEM-EUSO collaboration to the EUSO-SPB2 project, and the
invaluable work of the administrative and technical staff at our home institutions.
\end{acknowledgments}

\section*{Data availability}
The data used in the analysis described in this article are openly available~\cite{SPB2CTdata}.

\appendix

\section{The acceptance calculation}
\label{app:acceptance}

\subsection{Photoelectrons and bifocal optics}
\label{sec:mc-units}

Simulated nearly horizontal cosmic-ray air showers generate Cherenkov light that crosses nearly
$200$~km of atmosphere, where Rayleigh scattering and ozone attenuate shorter wavelengths, and
arrives with a mean wavelength near $680$~nm. The peak of the sensor response occurs at
${\sim}450$~nm~\cite{SPB2Mission}. The resulting detection efficiency is about $0.29$ and varies
with the photon path lengths. The pixels in the \CT{} are not behind a filter. No single
photon-to-photoelectron conversion is applied. The simulated signal of photoelectrons is determined
by the photon detection efficiency as a function of wavelength.

The bifocal mirror separates the incident light into two spots an equivalent distance of two pixels
apart (Sec.~\ref{sec:ct}). Because the image is split, the brightest pixel of a triggering shower
receives about $0.71$ of what a single-focus mirror would deliver.

\subsection{Geomagnetic field}
\label{sec:bfield}

The Cherenkov light of each simulated shower is calculated including the deflection of shower
electrons and positrons in the geomagnetic field. The field is that of the fourteenth-generation
International Geomagnetic Reference Field~\cite{IGRF14} at the position of the balloon during the
observation, $31.90^\circ$\,S, $154.35^\circ$\,W and $23.1$~km altitude, on 2023 May 14 at
06:00~UTC: a strength of $43.08$~\si{\micro\tesla}, an inclination of $-51.58^\circ$ and a
declination of $+18.65^\circ$. Over the observation time window of the five candidates, the
geomagnetic field changes by less than $0.2\%$ in strength and $0.12^\circ$ in direction. It is held
fixed along the shower trajectory in the simulation.

The calculation of charged particle deflection in the magnetic field follows
Refs.~\cite{Cummings:ICRC2023,Hillas:1982}. The electrons and positrons are divided into groups of
energy. A particle of total energy $E$ at an angle $\theta_e$ to the shower axis spirals around the
field with a gyroradius $p/(ec|B|)$ over an effective path length $L = X/\rho$, with
\begin{equation}
X = 30~\mathrm{g\,cm^{-2}}\,(E/21~\mathrm{MeV})^{0.4}\,\mu/(1+36~\mathrm{MeV}/E),
\end{equation}
$\mu=(2\sin(\theta_e/2))^{0.4}$ and $\rho$ the local air density, and emits its Cherenkov light
uniformly along the turn. Only the component of the field perpendicular to the shower axis deflects
the particles. Electrons and positrons turn in opposite senses, and each produce half of the light.
At every step along the shower, the field-free angular distribution of the Cherenkov light is
rotated by this mixture of turns, so the field changes only the angular distribution of the
Cherenkov light relative to the field-free distribution.

The bending of the light in our treatment was found to differ from that predicted by
\textsc{corsika}~7.7550 for the same geometry and field; this difference is the source of the
geomagnetic uncertainty in Table~\ref{tab:sys}.

\subsection{Focal-plane mask}
\label{sec:mask}

The instrumental trigger population of events that could mimic cosmic-ray events, described in
Sec.~\ref{sec:pathology}, is confined to the region of the focal plane instrumented by the
over-triggering matrix. These events are instrumental artifacts. The flight selection discards
events triggered inside this region. The same mask is applied to the simulation.

Because it is a geometric cut on the focal plane, the mask removes a fixed part of the field of view
rather than a part of the energy range, so it changes the normalization of the exposure without
changing its shape. Less than one eighth of the matrix row highest above the limb is masked, due to
the fact that both triggering pixels must be inside the masked region. The mask reduces the
effective aperture by ${\sim}5\%$.

\subsection{Energy interpolation}
\label{sec:interp}The aperture is interpolated between simulated energies by a
saturating turn-on function
\begin{equation}
  \avgAOm \;=\; A_\infty\left\{1-\exp\!\left[-a\,\log_{10}^{\,d}(E/E_0)\right]\right\},
  \label{eq:turnon}
\end{equation}
fitted as a function of energy for $E>E_0$ and zero below. Weighted by the uncertainties of
Table~\ref{tab:aperture}, the fit gives $\log_{10}(E_0/\mathrm{GeV})=5.38$, $d=6.33$,
$a=1.68\times10^{-4}$ and $A_\infty=7.3$~km$^2$\,sr. Saturation is not reached by $10^{8}$~GeV,
where $a\,[\log_{10}(E/E_0)]^{d}\leq0.07$, so over the simulated range the function is nearly
indistinguishable from
\begin{equation}
    \avgAOm \;\simeq\;A_\infty a\,[\log_{10}(E/E_0)]^{d},
   \label{eq:turnonapprox}
\end{equation}
with $A_\infty a=1.2\times10^{-3}$~km$^2$\,sr; $A_\infty$ and $a$ are not separately constrained.

The fit represented by the curve in Fig.~\ref{fig:band}(a) ($\chi^2=8.7$ for 6 degrees of freedom
using Eq.~\eqref{eq:turnon}) reproduces the measurements to better than $2\%$ at and above
$10^{7.25}$~GeV. The two largest residuals at the lowest energies are the weakest point in the
interpolation of the aperture. Interpolating it log-log through the bins instead (exact at every bin
center, zero below the lowest) changes the inferred flux by $0.2\%$. It covers both the shape
between bins and the impact of the energy extrapolation below $10^{5.75}$~GeV, which accounts for
$0.1\%$ of the predicted event rate.

The effective apertures for the $10^{5.75}$ and $10^{6}$~GeV energy bins come from only four
triggers (two protons, one helium, one oxygen) from more than $3\times 10^6$ simulated showers, all
four just above threshold, so the fit is weakly constrained there. The expected number of events
below $10^{6.25}$~GeV is $8\%$ of the total.

\subsection{Primary composition}
\label{sec:composition}

The aperture of Table~\ref{tab:aperture} is evaluated assuming a cosmic-ray composition of $25\%$
each of protons, helium, oxygen and iron. Each primary species is simulated in the same
configuration. The helium, oxygen and iron simulations were performed with a total of
$6.90\times10^{6}$ throws (combined) to yield $1154$ triggers for the $50$~$\pe$ threshold. For
proton primaries, $539$ simulated events triggered for $2.27\times10^{6}$ throws. The ratio of the
iron to the proton effective aperture ranges over $0.55$--$0.97$ from cosmic ray energies
$10^{7}$~GeV to $10^{8}$~GeV. Composition most strongly affects lower energies, where the iron to
proton effective aperture ratio falls to $0.15\pm0.07$ at $10^{6.25}$~GeV. In the simulation with
$\sim 8.5\times 10^5$ throws, iron primaries do not yield any triggered events below
$10^{6.25}$~GeV.

\looseness=-1 Because no nucleus triggers more readily than a proton near threshold, the effective
aperture would be overestimated with a pure proton composition relative to the equal mix of four
primary species. Using the cosmic-ray flux determined from the weighted mean of all-particle
measurements, proton primaries alone would raise the expected number of events by $70\%$. A pure
iron cosmic-ray composition would lower the number of events by $46\%$. Weighted by the composition
of Ref.~\cite{Lv2025}, in which protons are $15$--$44\%$ of the flux over the energy bins that
include $84\%$ of the expected events, and interpolating the aperture in $\langle\ln A\rangle$
between the four simulated primaries, the expected number of events is $6.5\%$ higher than with the
equal mix, and the inferred cosmic-ray flux is $5\%$ lower. With the compositions of H3a, GST and
IceCube/IceTop the inferred flux is $3\%$ higher, $5\%$ higher and $1\%$ lower. Together with the
cosmic ray composition of Ref.~\cite{Lv2025}, these give the composition entry of
Table~\ref{tab:sys}.

\subsection{Signal of simulated and observed showers}
\label{sec:pedist}

\begin{figure}[t]
\includegraphics[width=\columnwidth]{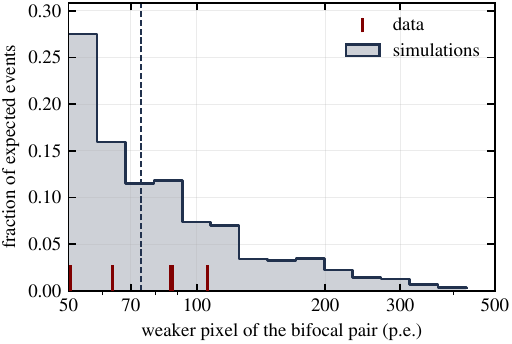}
\caption{\label{fig:pedist}The weaker-pixel signal of the best bifocal pair expected from the
simulation, normalized to unit area. The dashed line is its median. The red ticks show the five
candidates. The left edge is the $50$~$\pe$ threshold.}
\end{figure}

Requirement~4 (see Sec. \ref{sec:cuts}) imposes a cut on the weaker (less bright) pixel of the best
bifocal pair in one $10$~ns bin. Folding the simulation throws of Table~\ref{tab:aperture} that meet
the selection cuts with the weighted mean of the published spectra gives the distribution of events
the instrument should see as a function of the weaker pixel $\pe$ of the bifocal pair, shown in
Fig.~\ref{fig:pedist}. The fraction of expected events is dominated by showers that only just meet
the minimum $\pe$ trigger requirement. The median of the distribution is $74$~$\pe$ (shown with the
vertical dashed line in Fig.~\ref{fig:pedist}), $24$~$\pe$ above the threshold. Eighty-four percent
of the distribution lies below $142$~$\pe$ Its shape is set by the energy dependence of the
effective aperture at low energy and its threshold rather than by the cosmic-ray spectrum. With the
TALE or IceTop spectrum alone instead of the weighted mean of cosmic ray flux measurements, the
median of the distribution moves by less than $5$~$\pe$

The five candidate events lie within the $3$rd to $74$th percentiles of the distribution of
simulated events as a function of the weaker pixel $\pe$, with a mean of $0.47$ compared to the
expected value of $0.5$. A one-sample Kolmogorov--Smirnov test, exact at this $n$, gives $D=0.262$
and $p=0.806$, so the $\pe$ distribution of the candidate events is consistent with the distribution
of simulated showers. Given five events, this establishes consistency rather than confirmation, the
critical value at $5\%$ being $D=0.563$. The test is of the shape alone. The comparison depends on
the photoelectron scale of the data relative to the simulation, which the rate derived in
Sec.~\ref{sec:flux} also tests. An offset common to both would not impact this comparison.

\subsection{Elevation of simulated and observed showers}
\label{sec:elevation}

\begin{figure}[t]
\includegraphics[width=\columnwidth]{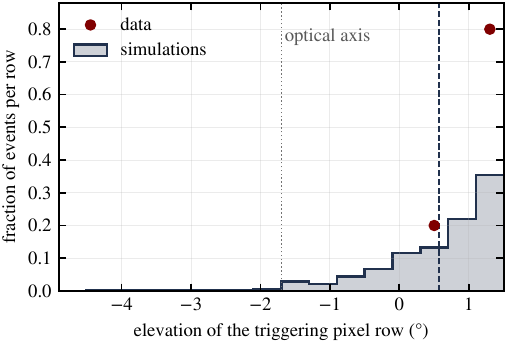}
\caption{\label{fig:elevation}Comparison of the elevation angle distribution of the 5 data events
(large dots) and the simulation (histogram). The elevation angle of the triggering pixel row is
shown as the fraction of the events in each pixel row. The dashed vertical line denotes the
simulation mean. The dotted vertical line marks the optical axis.}
\end{figure}

The trigger records the pixel row of the bifocal pair that fires, and so the elevation of the pair
on the sky spans from $+1.3^\circ$ for pixel row~0, the row highest above the limb, decreasing in
steps of $0.40^\circ$. Weighting the triggered throws of Table~\ref{tab:aperture} as in
Sec.~\ref{sec:pedist} gives the distribution of simulated events as a function of elevation angle
shown in Fig.~\ref{fig:elevation}. The simulated events are concentrated at the top of the field of
view: $35\%$ are in pixel row~0 and $82\%$ in pixel rows~0--3, namely, the matrix row highest above
the limb. The mean elevation is $+0.57^\circ$.

Four of the five candidate events are in pixel row~0 and the fifth in row~2 (Table~\ref{tab:cands}),
all in the matrix row highest above the limb, at a mean elevation of $+1.14^\circ$. If the five
candidate events are drawn from the simulated distribution, all five fall in that matrix row with a
probability of $0.38$. Based on the simulation, the probability of 4 or 5 events arriving in pixel
row~0, or of a mean elevation angle as high as observed, is $0.06$. Thus, the candidate events lie
somewhat higher in the field of view than the simulated showers. However, with only 5 events the
significance is not large.

\subsection{Generation geometry}
\label{sec:geometry}

Tuning the generation plane size and direction window for each energy rung
(Table~\ref{tab:aperture}) is computationally more efficient than using one geometry for all
energies, since at low energies only a smaller range of generation plane and directional window can
produce showers that satisfy the trigger conditions. The larger size of the Cherenkov pool at higher
energies results in more possible shower geometries triggering.

\subsection{Ideal telescope elevation}
\label{sec:idealangle}

During these observations, the optical axis of the telescope was chosen such that the lower edge of
the field of view was aligned with the Earth's limb. However, as Fig.~\ref{fig:elevation} shows,
this configuration leaves a large portion of the detector insensitive to cosmic rays. Based on
simulations, the ideal elevation angle to detect the maximum number of cosmic rays at 22.2~km is
${\sim}{+}1^\circ$. Had the telescope been raised to its maximum elevation angle of $+0.2^\circ$
during these observations, we estimate the expected number of events would have been between $24\%$
and $44\%$ larger. The PBR telescope will have a larger range of possible elevation
angles~\cite{PBR} than the \CT{} on EUSO-SPB2.

\section{Clouds}
\label{app:clouds}

Clouds were present on the night of the observation. Their effects enter Table~\ref{tab:aperture}
directly, because the MERRA-2 profile is included in the Cherenkov light path of the simulation run,
rather than applied afterward as a re-scaling of a clear-sky aperture. This appendix describes the
cloud field and the way it is applied in the event simulation.

\subsection{Cloud modeling}
\label{app:cloudfield}

\begin{figure*}[t]
\includegraphics[width=\textwidth]{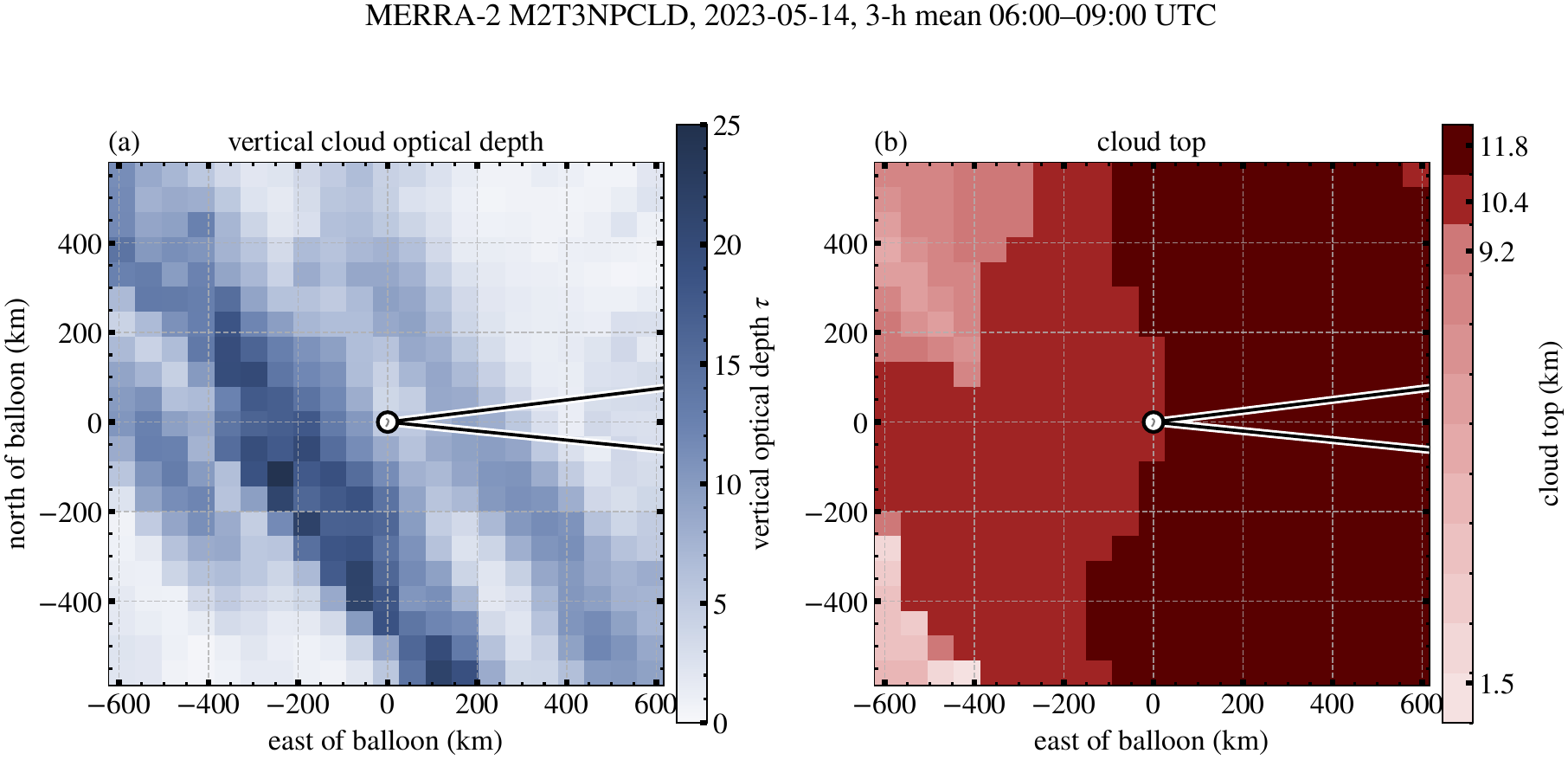}
\caption{\label{fig:cloudmap}The field the light crossed, from the MERRA-2 M2T3NPCLD
reanalysis~\cite{MERRA2,MERRA2cld} for 2023 May 14. Distances are measured from the balloon, at its
mean position during the observation, $31.96^\circ$\,S, $154.34^\circ$\,W. Panel (a) shows the
vertical cloud optical depth $\tau$ and panel (b) the altitude of the cloud top, quantized to the
reanalysis pressure grid. The eastward wedge marks the $\pm6.4^\circ$ field of view. The balloon's
track over the observation window (06:00--06:42~UTC) is drawn to scale inside its marker.}
\end{figure*}

The instrument's infrared cloud camera was coaxial with the \FT{} and measured only the region
directly below the balloon~\cite{SPB2Mission}. However, what matters for a Cherenkov observation is
the atmosphere 100--200 kilometers away along the line of sight, so the cloud field is taken from
the MERRA-2 reanalysis~\cite{MERRA2,MERRA2cld}, the three-hourly mean covering 06:00--09:00~UTC,
shown in Fig.~\ref{fig:cloudmap}. The balloon's motion during the observation time window was
smaller than the size of the circular marker centered at the mean balloon position. One MERRA-2
reanalysis cell is $55.7\times59.0$~km, with each cell's vertical optical depth and cloud top
altitude shown in the left and right panels of the figure, respectively.

The telescope pointed east throughout the observation (Sec.~\ref{sec:obs}), so the cloud field the
light crossed is the field along that bearing. The azimuthal field of view is shown with the solid
lines. Directly below the telescope, the cloud top height is $10.4$~km with an optical depth of
$5.15$, which is a smaller optical depth than cells more important to cosmic-ray signal propagation.
Over the $\pm6.4^\circ$ field of view and over distances of $100$--$200$~km, the median cloud top is
$11.8$~km, and the median column optical depth $9.27$.

The MERRA-2 reanalysis shows that two cloud layers are present: a liquid boundary-layer cloud from
$0.5$ to $2.5$~km and above that, a gap at $2.5$--$4.9$~km followed by a mixed-phase layer whose
median cloud top is at $11.8$~km along the line of sight. Its cloud fraction peaks at $0.65$ near an
altitude of $9.2$~km. The reanalysis cell of the balloon has clouds with column optical depths of
$3.0$ in water and $2.1$ in ice, typical of subtropical marine stratus rather than deep convection.
The lower cloud layer does not impact the aperture calculation, because any light from air showers
emitted below the upper cloud top is already blocked.

An uncertainty associated with the inclusion of cloud effects is the cloud grid size. The cloud top
is quantized by the reanalysis pressure grid ($11.8$~km is the $200$~hPa level and $10.4$~km the
altitude of the next step in the pressure grid). The potential impact of the altitude uncertainty of
$1.4$~km is larger than the impact of the uncertainty due to the spread in optical depth. To
estimate the uncertainty from the cloud top height, we note that every cell in the field of view at
the level $13.6$~km and above shows zero cloud fraction. We take an opaque cloud with its top at
$13.6$~km as an upper bound. This change of the cloud height and opacity does not change the
effective aperture because the triggering light in the simulation is emitted at altitudes above
$15.7$~km.

\subsection{Method}
\label{app:cloudmethod}
The simulation is performed with a uniform cloud top at $11.8$~km and a fixed column optical depth
of $9$. The cloud layer was implemented with a tabulated vertical aerosol optical depth profile to
attenuate light along the true light path using the machinery used to calculate the Cherenkov
transport. The cloud model changes only the optical-depth difference between the two ends of a path,
so light emitted just below the cloud top is attenuated due to the thin slab it crosses rather than
for the whole column optical depth. Thus, the simulation uses a finite optical depth rather than
imposing a binary cut (whether the shower begins above or below the cloud top).

The largest effect is whether the light was emitted below the cloud top. In principle, showers may
be initiated above the clouds, but light may enter clouds in transit to the telescope. Of the
simulated $657\,741$ light-bearing samples emitted above $12$~km, only $372$ have a path that
re-enters the cloud, and they carry only $0.03\%$ of the above-cloud light.

We note that the simulated cloud deck is taken to be uniform, while the real cloud deck is more
patchy at large range than at small distances. Along the field of view, the optical depth is at or
above $5$ over all of the $100$--$200$~km (the nominal range of the shower development), with $94\%$
of the field of view with $\tau\geq 5$ in the range of $200$--$300$~km and $20\%$ for
$300$--$400$~km, and nowhere beyond $400$~km. Additionally, the average cloud fraction in the field
of view was $0.88$ rather than unity, though for a near-horizontal path of this length, a broken
cloud deck behaves much more like a uniform one than the fraction suggests.

\section{Health LEDs}
\label{app:hled}

\begin{figure}[h]
\includegraphics[width=\columnwidth]{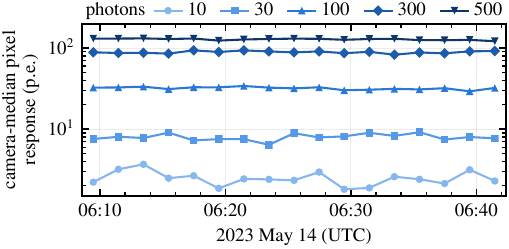}
\caption{\label{fig:hled}Camera-median pixel response to the five HLED flash levels in each
acquisition of the above-the-limb observation window, labeled by the nominal number of photons per
$6\times6$~mm$^2$ on the focal plane.}
\end{figure}

The response of the detector was monitored throughout the observation by a pair of redundant HLEDs.
These were placed below the camera at the focus of the telescope. Following each run, one or the
other HLED emitted a sequence of flashes of ${\sim}10$~ns width with increasing photon densities.
These sequences were read out with a forced trigger to measure any change in the photon detection
efficiency of the SiPMs. The current driving the HLEDs was temperature compensated such that the
intensity of the flashes remained constant. The flashes were calibrated to provide 10, 30, 100, 300
and 500 photons per $6\times6$~mm$^2$ area on the focal plane. The wavelength of the flashed light
was 400~nm. The response of the instrument throughout the observation remained constant, as shown in
Fig.~\ref{fig:hled}.

\section{Accidental bifocal coincidences and the p.e. threshold}
\label{app:accidental}

Noise, either instrumental or from the night sky background, can satisfy the bifocal trigger
condition described in Sec.~\ref{sec:cuts}. This appendix describes how the accidental bifocal
coincident rate is evaluated and how the $\pe$ threshold is set.

The camera comprises $512$ pixels in $64$ chips of eight channels each, with sixteen chips in each
of four rows. The bifocal optics place the two images of a point source in the same channel of two
horizontally adjacent chips, so the bifocal trigger condition is:

\begin{enumerate}
  \item in each of two adjacent chips, one channel (pixel) reaches a minimum $\pe$ threshold in the
        same $10$~ns time bin;
  \item the two channels occupy the same position within their respective chips.
\end{enumerate}

Sixteen chips to a row give fifteen adjacent pairs and four rows give $60$ pairs, or $480$ pixel
pairs that can satisfy the bifocal trigger condition.

The accidental bifocal coincidence rate evaluation is based on the recorded event traces. Each event
has 512 time samples, with approximately 250 samples before the trigger pulses, which are positioned
at the center of the time string of each event's time samples. The strategy is to use the prepulse
data that record the noise in each pixel. To avoid the filter edge at the start of the trace and to
remain well separated from the trigger pulse, time samples in bins 16--208 are used in this
analysis, denoted the pre-pulse data.

An accidental coincidence occurs when two independent fluctuations, bifocally placed, land in the
same $10$~ns time bin. Each pixel amplitude is evaluated using its mean pedestal value for time bins
16--208 and scaled by a factor of 1/9.39 to obtain the number of $\pe$ \cite{Trinity}.
Over-triggered events and the masked chips are excluded.

To ensure that only independent fluctuations are included, the accidental trigger rate is evaluated
by searching each event's pre-pulse amplitudes for bifocal pairs across all camera pixels, where one
pixel is above threshold at time bin $t$ and its partner, at time bin $t+\delta$ for fixed $\delta$.
For $t+\delta>208$, the time is wrapped back to $t=16$ and continued. The accidental coincidence
rate evaluated this way is largely independent of $\delta$ for a range of values of $\delta$. For
example, for the minimum $\pe$ threshold of 20 $\pe$, the rate for $\delta=13$ differs from the rate
of $\delta = 67$ by $5\%$. This establishes that the accidental coincidence rate comes from
independent fluctuations. Accounting for pixel-by-pixel differences, the accidental trigger rates
for $\pe$ thresholds between 15--20 are $\sim 1.5$ times larger than the rate evaluated with
camera-wide re-shuffling of the amplitudes.

\begin{figure}[t]
\includegraphics[width=\columnwidth]{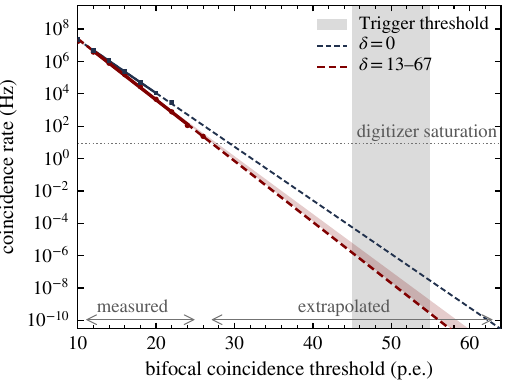}
\caption{\label{fig:accrate}Rate of expected bifocal coincidences against the coincidence threshold.
The red curve is the accidental rate from the time-shifted control ($\delta=13$--$67$, see text)
extrapolated from the coincidence rate determined by the pre-pulse data (red markers). The dark blue
curve counts same-sample coincidences directly, fitted to pre-pulse results with $\delta=0$ (dark
blue markers). The vertical grey band shows the range of 45--55 $\pe$ }
\end{figure}

The accidental bifocal coincidence rate as a function of the bifocal coincidence threshold in $\pe$
is shown in Fig. \ref{fig:accrate}. The red markers show the accidental coincidence rate that
results from varying $\delta$ between $13$--$67$. The log-linear fit and extrapolation with the
associated error are shown with the red dashed line and band. The blue markers and the extrapolated
blue dashed line show the accidental coincidence rate when $\delta=0$. The blue and red lines have
nearly the same slope, indicating that the majority of noise is not correlated in time.

The expected number of accidental coincidences falls log-linearly with the threshold, by a factor of
ten every 2.6~$\pe$ for the rate fitted by the red dashed line between $12$ and $24$~$\pe$ and
extrapolated to larger $\pe$ thresholds. Based on the pre-pulse data analysis, over the observation
time of 2005 s, the expected number of events for a threshold of $40$~$\pe$ is 0.24, and for
$50$~$\pe$, the expected number of accidental coincidences is $4.0\times 10^{-5}$.

Absent an additional hardware trigger threshold, the accidental trigger rate from the extrapolation
of the time-shifted control, including the uncertainty in the fit, yields a bifocal coincident
threshold of $39$~$\pe$, with a band of $38.1$--$40.0$~$\pe$ across estimators and fit ranges, for
less than 1 event in 2005 s at the $90\%$ confidence level. The stricter requirement of a $90\%$
probability of no accidental at all, namely an expectation of less than $0.105$ in 2005 s, requires
the threshold of $42$~$\pe$ As discussed below, we use a 50 $\pe$ threshold where the accidental
coincidence rate is negligible.

The hardware trigger, as opposed to the offline cut used for the pre-pulse accidental coincidence
analysis, imposes a separate threshold condition. The hardware trigger required a two-chip
coincidence and was live for the whole $2005$~s observation time. Of the $2412$ usable events,
$2366$ were triggered by the over-triggering matrix identified in Sec.~\ref{sec:pathology}; the
remaining $46$ events are spread over fourteen other chip pairs and include the five cosmic ray
event candidates. Removing fully lit matrices, and imposing the bifocal coincidence condition in one
time bin, yields 5 events when the threshold is in the range of 31.8--50.5 $\pe$ A threshold above
50.5 $\pe$ and below 62.5 $\pe$ yields 4 cosmic ray candidate events.

The hardware trigger is a discriminator that is set by one DAC value applied to the whole camera.
This fixes the threshold in ADC rather than the $\pe$ threshold. The trigger threshold of
${\sim}470$~ADC counts translates to a range in photoelectrons due to variations in gain. With the
median $\pe$ threshold of $50.0$~$\pe$, $95\%$ of pixels have thresholds between $45$ and $55$~$\pe$
This range, shown as the vertical grey band in Fig. \ref{fig:accrate}, is used for the systematic
uncertainty in Table~\ref{tab:sys}.

\makeatletter
\def\bibsection{\par\begingroup\baselineskip26\p@\bib@device{\hsize}{245.5\p@}\endgroup
  \nobreak\@nobreaktrue\addvspace{19\p@}}
\makeatother
\bibliographystyle{apsrev4-2}
\bibliography{refs}

\end{document}